\documentclass[aps,prd,reprint,twocolumn,superscriptaddress,nofootinbib]{revtex4-2}

\usepackage[T1]{fontenc}
\usepackage{amsmath,amssymb,amsfonts}
\usepackage{graphicx}
\usepackage{bm}
\usepackage{hyperref}
\usepackage{xcolor}
\usepackage{physics}
\usepackage{mathtools}

\definecolor{francescoColor}{rgb}{0.0, 0.5, 0.8}
\definecolor{davidColor}{rgb}{0.8, 0.2, 0.2}
\definecolor{todoColor}{rgb}{0.9, 0.6, 0.0}

\newcommand{\orcid}[1]{\href{https://orcid.org/#1}{\includegraphics[width=8pt]{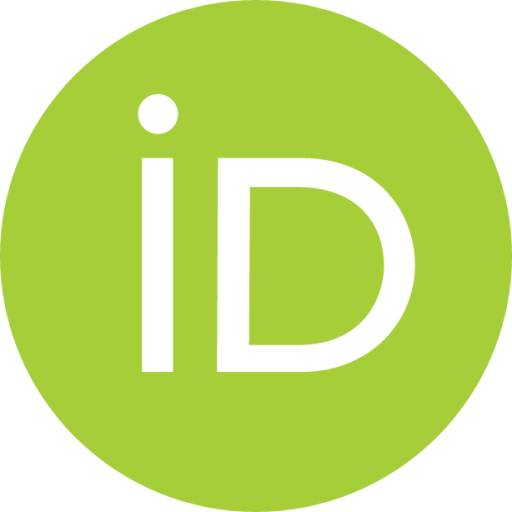}}}

\newcommand{\scrip}{\mathcal{I}^+}

\newcommand{\pdu}{\partial_u}
\newcommand{\pdr}{\partial_r}
\newcommand{\gzz}{\gamma_{z\bar z}}
\newcommand{\gzzi}{\gamma^{z\bar z}}
\newcommand{\zb}{\bar z}
\newcommand{\half}{\tfrac12}
\newcommand{\Cdat}{\mathcal E}
\newcommand{\mdat}{\mathfrak m}
\newcommand{\Qsoft}{Q_{\rm soft}}
\newcommand{\Nu}{\mathcal N_u}

\newcommand{\calH}{\mathcal H}
\newcommand{\os}{\mathrel{\hat=}}
\newcommand{\rin}{r_{\rm in}}

\begin{document}

\title{Radiative memory from light-front constraints in phase space}

\author{Francesco Gozzini}
\email{gozzini@thphys.uni-heidelberg.de}
\affiliation{Institute for Theoretical Physics, University of Heidelberg, Philosophenweg 16, D-69120 Heidelberg, Germany}

\author{David Maibach \orcid{0000-0002-5294-464X}}
\email{david.maibach@kuleuven.be}
\affiliation{Institute for Theoretical Physics, University of Heidelberg, Philosophenweg 16, D-69120 Heidelberg, Germany}
\affiliation{Institute for Theoretical Physics, KU Leuven, Celestijnenlaan 200D, B-3001 Leuven, Belgium}

\date{\today}

\begin{abstract}

   The memory effect is a permanent change of the radiative field of a massless theory that persists after a burst of radiation has passed. Through the soft theorems the memory engages in a close connection to asymptotic symmetries while it has simultaneously been derived on a field-equation basis without explicit use of such. To clarify the role of the symmetries, we perform a Hamiltonian analysis of Klein-Gordon, Maxwell and (linearized) Einstein theory on outgoing null cones. In this setting, the momentum conjugate to the radiative field is not independent but obeys a light-front constraint. Dirac's algorithm fixes the associated multiplier only up to one function of retarded time and the angles which we identify, outside the sources, with the news. Correspondingly, the memory emerges as the retarded-time integral of this undetermined function. We further show that the boundary term rendering the Hamiltonian non-differentiable gives rise to the symplectic structure of the radiative phase space at null infinity. With respect to this structure, we verify that the memory generates a uniform shift of the radiative data whereas the soft charge on a single cut does not generate any transformation. Asymptotic symmetries are found to act along the electric part of this shift, leaving the memory invariant while the flux of their charges captures its electric part. Considering the dual two-form formulation of the scalar field, we find that its gauge symmetry acts solely on a boundary datum that is absent in the scalar theory and can be removed by a choice of falloff conditions. We conclude that the memory originates from the constraint structure on null surfaces and does not rely on the presence of an asymptotic symmetry.

\end{abstract}

\maketitle

\section{Introduction}
When a burst of radiation has passed a distant observer, the radiative field need not return to the value it had before. For gravitational waves this permanent offset appears as a lasting relative displacement of freely falling test masses, the gravitational-wave memory effect \cite{ZeldovichPolnarev1974,BraginskyThorne1987,Christodoulou1991}. The effect is, even though most thoroughly studied in gravity, not peculiar to this particular theory. Similar effects can be observed in Maxwell theory, where an electromagnetic wave can leave a test charge with a residual velocity \cite{Bieri_2013}, or for a massless scalar field that transfers a net momentum to a test particle that carries scalar charge \cite{TolishWald2014}.

The study of gravitational memory has been pursued in several directions. On the observational side, the prospects of measuring it with the space-borne detector LISA have been assessed with a realistic time-domain response of the instrument \cite{InchauspeEtAl2025} and with a Bayesian analysis of individual massive black hole mergers \cite{CogezEtAl2026,ZossoEtAl2026}. On the theory side, memory has for instance been computed in broad classes of metric theories beyond general relativity (GR), where additional radiative fields act as further sources promoting a direct measurement to a test of beyond Einstein gravity \cite{HeisenbergYunesZosso2023,HeisenbergXuZosso2024,Zosso2025Isaacson,Maibach:2026wpz}. On the formal side, it has been tied to the infrared structure of gauge theories and gravity as one corner of the infrared triangle conjecture, uniting it with Weinberg's soft theorems \cite{Weinberg1965} and the asymptotic symmetries acting at future null infinity $\scrip$ \cite{Strominger2014BMS,HeLysovMitraStrominger2015,HMPS2014,StromingerZhiboedov2016,Pasterski2017,strominger2018lecturesinfraredstructuregravity}.

As for most of the above directions, investigations of the memory can rest on vastly different (but equivalent) descriptions of the same effect. Identifying a fundamental underlying mechanism, in particular regarding a definition of memory that is valid across field theories, is a difficult task. In the attempts of fully understanding the anticipated effect, a universal memory definition has gained in interest in recent literature. One prominent example is the computation of the memory from the field equations alone, expanded for a massless field in powers of $1/r$ at fixed retarded time $u$. An offset leading order component, the radiative field, is then given by the change of a Coulombic coefficient and by the out-flux that reaches $\scrip$ \cite{Bieri_2013,Winicour2014,SatishchandranWald2019}. This approach even captures beyond GR effects and proceeds in the same manner from the leading-order field equations \cite{HeisenbergYunesZosso2023,HeisenbergXuZosso2024}. The role of asymptotic symmetries in this approach, however, stays obscure. This is in sharp contrast to the symmetry-focused derivation of memory in which it embodies the transition between two vacua that are related by an asymptotic symmetry, a large gauge transformation or a supertranslation. In this context, the soft theorem is associated with the Ward identity of that symmetry \cite{HMPS2014,HeLysovMitraStrominger2015,StromingerZhiboedov2016}. This superficial discrepancy raises the question of the role of asymptotic symmetry for origin of memory, together with the desire for a fundamental description of it.

Whether a symmetry is at work is a question that the field equations by themselves do not immediately reveal. It requires a canonical formulation, i.e., a phase space of initial data on a chosen surface, a Poisson bracket on it and a Hamiltonian that generates the evolution. In such a formulation a symmetry is a transformation of the data that is generated by a charge through the bracket. The canonical formulation that corresponds to the field-equation approach is fixed by the coordinate choice $u,r,z,\bar z$\footnote{In alignment with literature, we use complex angular coordinates $z,\bar z$} in convolution with the large-$r$ expansion along the outgoing null rays. In other words, the data are given on the outgoing null cone $\Nu$ and are evolved in $u$. This is the characteristic initial value problem, and its well-known property is that the field equations do not determine the retarded-time dependence of the radiative coefficient, which may be prescribed freely \cite{BondiVanDerBurgMetzner1962,Sachs1962,SatishchandranWald2019,MadlerWinicour2016}. The corresponding Hamiltonian analysis therefore takes $\Nu$ as the initial surface and $u$ as the time \cite{NagarajanGoldberg1985,Torre1986,GonzalezLabrinMiskovic2023,GonzalezLabrinMiskovic2025,DordevicMiskovic2026}. 
On a null surface the momentum conjugate to the radiative field is not independent of the field but fixed by its derivative along the generators of the surface. In Dirac's terminology this is a primary constraint that is present in addition to the constraints associated with gauge symmetries. We refer to constraints of this type as \emph{light-front constraints}. The bracket of this constraint with itself is a derivative along the generators and hence has a kernel, as is familiar from light-front field theory \cite{MaskawaYamawaki1976,BarnichMajumdarSpezialeTan2024}. Due to this kernel the Dirac procedure leaves one function of $u$ and of the angles in the Hamiltonian undetermined. In recent works, this zero mode has been attached to a set of charges and a new asymptotic symmetry \cite{GonzalezLabrinMiskovic2023,GonzalezLabrinMiskovic2025,DordevicMiskovic2026}. 

A second canonical formulation makes a different choice of surface and works on $\scrip$ directly. A point of its phase space is not the field at one retarded time but the entire retarded-time history of the radiative coefficient on $\scrip$. The symplectic structure of Ashtekar and Streubel \cite{AshtekarStreubel1981} pairs this coefficient with its derivative along $u$, the news \cite{AshtekarStreubel1981,Ashtekar1987}. Retarded time is here a coordinate on the surface that carries the data and not an evolution parameter. Asymptotic symmetries act as transformations of this phase space. Their charges are defined on cuts of $\scrip$ and are not conserved, the change between two cuts being a flux of radiation \cite{WaldZoupas2000}. Memory, here, is defined as the difference of the radiative coefficient between the two ends of $\scrip$ and is thus a function on this phase space, so that its relation to the symmetry can be examined directly. For Yang--Mills theory a Hamiltonian reduction on a null hypersurface has recently been conducted in \cite{RielloSchiavina2024}. It was found that the soft symmetry is a residual gauge symmetry, while the memory labels the superselection sectors of the reduced phase space. Other works treat the relation between the news and the shear as a second-class constraint and show with the resulting Dirac brackets that the memory is a proper observable which is not central\footnote{We here refer to the definition of \textit{central observable} as an observable that Poisson-commutes with all other observables, so it generates no transformation on the phase space.}, whereas the shear on a single cut is not a proper observable by itself \cite{AndradeSilvaSpeziale2026}. The constraint used thereby has the same form as the one on the cone, with the roles of $r$ and $u$ exchanged.

The two formulations describe the same radiation, yet they assign different roles to its zero-frequency part: on the cone it carries a new asymptotic symmetry, at $\scrip$ it is a superselection label or an observable that is not central, and in the soft-theorem literature it is a Goldstone boson \cite{HMPS2014,HeLysovMitraStrominger2015} or a central edge mode \cite{CampigliaFreidelHopfmullerSoni2019}. The purpose of this work is to demonstrate that the approaches are in fact closely related by the memory effect itself. We show that, on the part of the cone outside the sources, the undetermined function of the cone analysis is the news, and that its retarded-time history is a point of the radiative phase space at $\scrip$. We further show that, taken on a single cut of $\scrip$, the charge attached to the zero mode does not generate a transformation of the data on the cone. Only the difference of the field between the two ends of the generators of the null cone does: it generates is a uniform shift of the radiative coefficient. This is the cone-counterpart of the statement at $\scrip$ that the shear on a single cut is not a proper observable \cite{AndradeSilvaSpeziale2026}. The roles assigned to the zero frequency part across literature thereby turn out to belong to different objects. The superselection label and the observable that is not central are the memory, i.e., the integral of the news over $u$. The Goldstone boson is the coordinate along the uniform shift of the radiative coefficient, which is the direction in which the asymptotic symmetries act. The symmetry found on the cone is this same shift restricted to a single cone, and the central edge mode is a charge of the dual two-form description. 
In the process of building bridges between the two canonical formulations, we further establish a clear origin of memory and identify the role of the symmetries in the full picture. The key take-away boils down to the identification of memory as a property of the constraint structure on null surfaces. The asymptotic symmetries are found to shift the datum on which the memory is recorded while leaving the memory itself unchanged. Where such a symmetry exists, the flux of its charge measures the electric part of the memory. Importantly, however, the memory is present also in its absence.

This work is organized as follows: In Sec.~\ref{sec:leaf} we set up the canonical description on outgoing null cones. We introduce the light-front constraints and relate the undetermined part of their multipliers to the news and the memory. Sec.~\ref{sec:scri} connects this description to the radiative phase space at null infinity and determines the role of the asymptotic symmetries and of their charges. In Sec.~\ref{sec:scalar_field_dual} the results are applied to the scalar field and its dual two-form. We conclude with a discussion in Sec.~\ref{sec:discussion}. Technical details on the radial equations, the symplectic flux through null infinity and the two-form are collected in Appendices~\ref{app:radial}, \ref{app:flux} and \ref{app:twoform}.

\section{The characteristic problem on null cones, zero modes and the memory}
\label{sec:leaf}
We start by setting up the canonical description on outgoing null cones and bring it into the form in which it can be united with the description at null infinity. As an illustrative example, we treat the scalar field where relevant structure appears without a gauge redundancy.

\subsection{Setting and notation}
\label{sec:setting}
We work on Minkowski space in retarded coordinates $(u,r,z,\zb)$,
\begin{align}
\label{eq:metric}
\dd s^2&=-\dd u^2-2\,\dd u\,\dd r+2r^2\gzz\,\dd z\,\dd\zb\,,\notag\\
\gzz&=\frac{2}{(1+z\zb)^2}\,.
\end{align}
Angular indices $A,B\in\{z,\zb\}$ are raised with $\gzzi\equiv1/\gzz$, $D_A$ is the covariant derivative of the unit sphere, $D^2\equiv D^AD_A$, and $\oint\dd^2z\,\gzz$, with $\dd^2z\equiv2\,\dd x\,\dd y$ for $z=x+iy$, is the integral over the unit sphere. The outgoing null cone $\Nu$ is defined as the surface of constant $u$. The coordinate $r$ is an affine parameter along its generators (outgoing null rays), which run from an inner end $r=\rin$ to the cut $S_u$ of null infinity $\scrip$ at $r\to\infty$. Two situations have to be distinguished. On a \emph{complete cone}, $\rin=0$, the generators start at a vertex at which the fields are smooth, and no sources are present. On an \emph{exterior cone}, $\rin>0$, the generators start on a world tube $\Gamma=\{r=\rin\}$ inside which sources or unknown fields may be present.

Away from the sources the fields evolve freely. Throughout this work, we consider a scalar field $\phi$, a Maxwell field $A_a$ with $F_{ab}=\partial_aA_b-\partial_bA_a$, and metric perturbation $h_{ab}$ of \eqref{eq:metric}, and we assume that near $\scrip$ they admit expansions in inverse powers of $r$,
\begin{align}
\label{eq:falloff}
\phi&=\frac{\phi_1}{r}+\frac{\phi_2}{r^2}+\dots\,,\qquad A_A=A^{(0)}_A+O(r^{-1})\,,\notag\\
h_{AB}&=r\,C_{AB}+O(1)\,,\qquad \gamma^{AB}C_{AB}=0\,,
\end{align}
with coefficients that depend on $(u,z,\zb)$. Falloffs of the remaining coefficients are subject to Appendix \ref{app:radial}. This excludes logarithmic terms, which appear when sources reach $\scrip$ \cite{SatishchandranWald2019,Winicour2014}. Accordingly, for the scope of this work, the sources are assumed to stay inside $\Gamma$ for the retarded times under consideration. We write $q\in\{\phi_1,A^{(0)}_A,C_{AB}\}$ for the \emph{radiative datum} on a cut $S_u$ of $\scrip$, $N\equiv\pdu q\in\{N_\phi,N_A,N_{AB}\}$ for its \emph{news}, and $\Delta X\equiv X(u_2)-X(u_1)$ for the change of a quantity between two cuts. It is convenient to rescale the fields such that they have a finite limit along the generators,
\begin{align}
\label{eq:qhat}
\hat q\in\Big\{\psi\equiv r\phi\,,\ A_A\,,\ \chi_{AB}\equiv\frac{h_{AB}}{r}\Big\}\,,\qquad \hat q\,\big|_{r\to\infty}=q\,.
\end{align}

In what follows, we make intensive use of Dirac's algorithm \cite{Dirac1950,Dirac-lectures,Henneaux-Teitelboim} computing the constraints of a given theory. For that purpose, we introduce the canonical variables on $\Nu$ as the field components $\varphi_I(x)$ and their momenta $\pi^I(x)$, $x=(r,z,\zb)$, with $\{\varphi_I(x),\pi^J(x')\}=\delta_I^J\,\delta(x-x')$, and $u$ is the evolution parameter. We denote primary constraints as $\Phi$ with $\Phi\approx0$ entering the total Hamiltonian with multipliers $\lambda$ as $H_T=\int\dd r\,\dd^2z\,(\mathcal H_c+\lambda\,\Phi)$. We make use of constraints smeared by a function $\eta$, i.e., $\Phi[\eta]\equiv\int\dd r\,\dd^2z\,\eta\,\Phi$. The symbol $\approx$ denotes equality on the constraint surface, and $\os$ equality on solutions of the constraints and of Hamilton's equations.

In the context of Dirac's algorithm, one constraint is of particular interest. Its existence can be directly linked to the Lagrangians on $\mathcal N_u$ containing no term quadratic in the velocities $\pdu\varphi_I$ of the radiative field components. The corresponding momenta are thus functions of the fields and of their derivatives within $\Nu$. This results in primary constraints of the form
\begin{align}
\label{eq:LFdef}
\Phi^I\equiv\pi^I-P^I[\varphi]\approx0\,,
\end{align}
where $P^I$ contains the derivative of the fields along the generators of $\Nu$. We call such a primary constraint a \emph{light-front constraint}\footnote{In past literature, they appear also as ``null-surface constraints'' \cite{NagarajanGoldberg1985}} if its brackets with itself do not vanish and are given by a first-order differential operator $\mathcal D$ along the generators,
\begin{align}
\label{eq:LFbracket}
\{\Phi^I[\eta_I],\Phi^J[\eta'_J]\}=&\int\dd r\,\dd^2z\;\eta'_J\,\mathcal D^{JI}\eta_I\notag\\&+(\text{boundary terms})\,.
\end{align}
Light-front constraints are thus second class in the bulk. This feature clearly distinguishes them from the first-class constraints of gauge theories, which are present on any initial surface. They express, in canonical terms, that on a characteristic surface the field and its velocity cannot be prescribed independently. The name refers to the front form of dynamics, in which data are given on a null plane \cite{Dirac1949,MaskawaYamawaki1976,BarnichMajumdarSpezialeTan2024}. The kernel of $\mathcal D$, its relation to the multipliers and to the boundary terms of the Hamiltonian are the subject of the remainder of this section.

\subsection{A simple example: the scalar field}
\label{sec:scalar}
We start by deriving the relevant structure exemplarily in massless Klein-Gordon theory. In the coordinates \eqref{eq:metric} the Lagrangian density is given by 
\begin{align}
\mathcal L=r^2\gzz\,\pdu\phi\,\pdr\phi-\half\,r^2\gzz\,(\pdr\phi)^2-\partial_z\phi\,\partial_{\zb}\phi\,.
\end{align}
It is linear in the velocity $\pdu\phi$ and the momentum is therefore a radial derivative of the field, which is the primary constraint
\begin{align}
\label{eq:Phi}
\Phi\equiv\pi-r^2\gzz\,\pdr\phi\approx0\,,
\end{align}
and $\mathcal H_c=\half r^2\gzz(\pdr\phi)^2+\partial_z\phi\,\partial_{\zb}\phi$. This is the light-front constraint of a scalar field, in the form known form quantization on null planes \cite{MaskawaYamawaki1976,BarnichMajumdarSpezialeTan2024} (see \cite{NagarajanGoldberg1985,GonzalezLabrinMiskovic2025,DordevicMiskovic2026} for an analysis on null cones). Its bracket with itself is, with $\zeta\equiv r\eta$,
\begin{align}
\label{eq:bracket}
\{\Phi[\eta],\Phi[\eta']\}&=\int\dd r\,\dd^2z\;\gzz\big(\zeta'\,\pdr\zeta-\zeta\,\pdr\zeta'\big)\notag\\
&=2\!\int\dd r\,\dd^2z\;\gzz\,\zeta'\,\pdr\zeta-\oint\dd^2z\,\gzz\,\big[\zeta\,\zeta'\big]_{\rin}^{\infty}\,.
\end{align}
The constraint is second class. The bulk term, however, is a first-order radial operator and vanishes for all $\zeta'$ if $\pdr\zeta=0$, that is, for the smearing $\eta=\epsilon(z,\zb)/r$ with $\epsilon$ an arbitrary function on the sphere. Writing $G[\epsilon]\equiv\Phi[\epsilon/r]$,
\begin{align}
\label{eq:Gbr}
\{G[\epsilon],\Phi[\eta']\}&=-\oint\dd^2z\,\gzz\,\epsilon\,\big[r\eta'\big]_{\rin}^{\infty}\,,\notag\\
\{G[\epsilon],G[\epsilon']\}&=0\,.
\end{align}
In literature this is expressed by saying that the second-class constraint contains a first-class zero mode \cite{GonzalezLabrinMiskovic2023,GonzalezLabrinMiskovic2025}. We highlight here that Eq. \eqref{eq:Gbr} shows that the statement refers to a space of smearing functions. Namely, $G[\epsilon]$ commutes with the constraints whose smearing obeys $r\eta'\to0$ at both ends, and for smearings of compact support $\epsilon/r$ is not admissible at all. We therefore call $\epsilon/r$ the kernel of the radial operator $\mathcal D\eta\equiv2\gzz r\partial_r(r\eta)$. The kernel condition fixes only the radial dependence of the smearing. Taking $\epsilon$ independent of $u$ is a choice, by which $G[\epsilon]$ denotes the same quantity on every cone. A smearing $\epsilon(u,z,\zb)$ would add to its change between two cones a term proportional to $\pdu\epsilon$, which reflects the change of the label and not of the field. 

The meaning of the kernel becomes clear through the consistency condition $\{\Phi,H_T\}\approx0$ which produces no further constraint. It is an equation for the multiplier,
\begin{align}
\label{eq:multeq}
2\,\pdr\big(r\lambda\big)=\pdr^2\psi+\frac{1}{r^2}\,D^2\psi\,,
\end{align}
of first order in $r$, so that $\lambda$ is fixed up to the kernel. Hamilton's equation $\pdu\phi=\delta H_T/\delta\pi=\lambda$ identifies the multiplier with the retarded-time derivative of the field, and Eq. \eqref{eq:multeq} with the wave equation. Its general solution can be anchored at either end of the generators of the null cone,
\begin{align}
\label{eq:lam-out}
r\lambda&=\nu+\half\,\pdr\psi-\half\,D^2\!\int_r^\infty\!\frac{\dd r'}{r'^2}\,\psi\,,\\
\label{eq:lam-in}
r\lambda&=\nu^{\rm in}+\half\big(\pdr\psi-\pdr\psi|_{\rin}\big)+\half\,D^2\!\int_{\rin}^r\!\frac{\dd r'}{r'^2}\,\psi\,,
\end{align}
with $\nu$ and $\nu^{\rm in}$ functions of $(u,z,\zb)$. The undetermined part of the multiplier, $\lambda\supset \nu/r$, thus lies along the kernel. Its coefficient $\nu$ is a property of the solution and must be distinguished from the smearing $\epsilon$, which is an arbitrary test function on the sphere. On the falloff class \eqref{eq:falloff} the two $r$-dependent terms of Eq. \eqref{eq:lam-out} vanish for $r\to\infty$. With $\pdu\psi\os r\lambda$ this gives
\begin{align}
\label{eq:Nc}
&N_\phi\os \nu\,,\qquad \pdu\psi\,\big|_{\rin}\os \nu^{\rm in}\,,\notag\\
&\nu=\nu^{\rm in}-\half\,\pdr\psi\,\big|_{\rin}+\half\,D^2\!\int_{\rin}^\infty\!\frac{\dd r}{r^2}\,\psi\,.
\end{align}
In other words, the function that the Dirac algorithm leaves undetermined is identified as the news. It can equally be labelled by the velocity $\nu^{\rm in}$ of the field on the inner boundary, and the two labels differ by a functional of the data on the cone. The remaining terms of Eq. \eqref{eq:lam-out}, expanded in $1/r$, determine $\pdu\phi_n$ for all $n\geq2$ in terms of $\phi_{n-1}$ \cite{SatishchandranWald2019}. Explicitly, with $\psi=\sum_{n\geq1}\phi_n\,r^{1-n}$ the order $r^{-n}$ of Eq.~\eqref{eq:lam-out} is the recursion $2n\,\pdu\phi_{n+1}+\big[n(n-1)+D^2\big]\phi_n=0$ for $n\geq1$, whose first member is $\pdu\phi_2=-\half D^2\phi_1$. The determined part of the multiplier thus fixes the evolution of all subleading coefficients without introducing another free function: their values on a later cut follow from the data on the first cone and from the history of $\nu$. The change $\Delta\phi_2$ between two cuts is the subleading ($1/r^2$) memory of the scalar field whenever $\phi_2$ settles to a constant at late times. Subleading memories are therefore not associated with further undetermined functions of the constraint algorithm\textcolor{red}{.} The coefficient $\phi_1$ alone evolves through $\nu$. We stress that $\nu$ is not a gauge parameter, since different choices lead to different solutions \cite{BarnichMajumdarSpezialeTan2024,DordevicMiskovic2026}. The arbitrary function of Dirac's algorithm stands here for information that the surface $\Nu$ does not carry.

\subsection{What determines the free function}
\label{sec:inner}
Where this information resides depends on the inner end of the generators of the null cone. On a complete cone, smoothness at the vertex requires $\psi(u,0,z,\zb)=0$ at all times, hence $\nu^{\rm in}=0$, and Eq. \eqref{eq:Nc} becomes
\begin{align}
\label{eq:vertex}
N_\phi\os-\half\,\pdr\psi\,\big|_{r=0}+\half\int_0^\infty\!\frac{\dd r}{r^2}\,D^2\psi\,.
\end{align}
The news is then a functional of the data on the cone, and nothing is left undetermined. Eq. \eqref{eq:vertex}, in this case, establishes the well-known observation that the characteristic initial value problem with data on a \textit{complete} cone is well-posed \cite{ChoquetBruhatChruscielMartinGarcia2011}, and every later cut of $\scrip$ lies in the domain of dependence of the cone. 

On an exterior cone, $\nu^{\rm in}$ is not fixed by the data at $r>\rin$. This is the world-tube formulation of the characteristic problem, in which the data consist of the field on an initial cone outside $\Gamma$ and of the retarded-time derivative of its radiative part on $\Gamma$ \cite{MadlerWinicour2016}. Eq.~\eqref{eq:Nc} translates this datum into the news. The simplest example is $\phi=Q(u)/r$, which solves the wave equation for $r>0$ and is the field of a point source of time-dependent strength at the origin. Here $\nu=\pdu Q$, i.e.,  the free part of the multiplier is fixed by whatever the world tube contains. On a complete cone the same configuration is singular at the vertex and not part of the phase space.

The canonical analysis therefore demonstrates the following: On the exterior part of an outgoing cone the multiplier of the constraint, Eq. \eqref{eq:Phi}, is fixed up to one function $\nu(u,z,\zb)$, which on shell is the news. This function is determined by the interior by regularity if the cone is complete and free of sources, and by the sources or by data on the world tube otherwise. For an isolated system described from outside it is free data, as in the analysis of Bondi and Sachs \cite{BondiVanDerBurgMetzner1962,Sachs1962}.

\subsection{Maxwell theory and linearized gravity}
\label{sec:spin12}
For the Maxwell Lagrangian $-\tfrac14\sqrt{-g}\,F_{ab}F^{ab}$ and for the Fierz--Pauli Lagrangian of $h_{ab}$ \cite{FierzPauli1939} the analysis proceeds in the same way \cite{NagarajanGoldberg1985,GonzalezLabrinMiskovic2023,GonzalezLabrinMiskovic2025}. The constraints are collected in Table~\ref{tab:cone}. They are second class through
\begin{align}
\label{eq:br12}
\{\Phi^{z}[\eta],\Phi^{\zb}[\eta']\}&=\int\dd r\,\dd^2z\,\big(\eta'\,\pdr\eta-\eta\,\pdr\eta'\big)\,,\notag\\
\{\Phi^{zz}[\eta],\Phi^{\zb\zb}[\eta']\}&=\int\dd r\,\dd^2z\,\frac{\gzzi}{2}\big(\zeta'\,\pdr\zeta-\zeta\,\pdr\zeta'\big)\,,
\end{align}
with $\zeta\equiv\eta/r$ in the second line, and all other brackets among them vanish. The radial operator $\mathcal D$ is the one of Eq. \eqref{eq:bracket}, and its kernel is again one function on the sphere per helicity. In the rescaled variables of \eqref{eq:qhat} the kernel direction, i.e., the transformation of the field that the kernel-smeared constraint $G[\epsilon]$ generates through the bracket, is in all three cases a shift that is constant along the generators, $\delta\hat q=\epsilon$.

\begin{table*}[t]
\caption{The light-front constraints on the cone. The kernel is the smearing for which the bulk part of the bracket vanishes; the last line gives the number of phase-space functions per point of the cone that remain after all constraints are taken into account.}
\label{tab:cone}
\renewcommand{\arraystretch}{1.5}
\begin{ruledtabular}
\begin{tabular}{lccc}
 & scalar field & Maxwell theory & linearized gravity\\\hline
constraint & $\pi-r^2\gzz\,\pdr\phi$ & $\Phi^z=\pi^z-F_{r\zb}$ & $\Phi^{zz}=\pi^{zz}-\tfrac{\gzzi}{2}\,\pdr\big(h_{\zb\zb}/r^2\big)$\\
kernel & $\epsilon/r$ & $\epsilon_z$ & $r\,\epsilon_{zz}$\\
multiplier on shell & $\pdu\phi$ & $\pdu A_z$ & $\pdu h_{zz}$\\
first-class constraints & none & $2$ & $8$\\
functions per point & $2-1=1$ & $8-4-2=2$ & $20-16-2=2$
\end{tabular}
\end{ruledtabular}
\end{table*}

The remaining constraints are first class and generate the gauge transformations: $\pi^u\approx0$ and the Gauss constraint $\partial_i\pi^i\approx0$ in Maxwell theory. In linearized gravity, they are four primary and four secondary constraints.\footnote{The secondary constraints with an angular index have non-vanishing brackets with $\Phi^{zz}$, $\Phi^{\zb\zb}$ and with each other. They become first class after a multiple of the light-front constraints is added, see Appendix~\ref{app:radial}.} Accordingly, Dirac's count of the theory's degrees of freedom, shown in the last line of Table~\ref{tab:cone}, gives one function per point and per helicity, in agreement with the free data of the characteristic problem \cite{MadlerWinicour2016,Reisenberger2008}. It is to be understood as 
\begin{align}
    \text{Canonical variables} &-2\times \text{first-class constraint} \notag\\&- \text{second-class constraint}\,.
\end{align}

For Maxwell theory and linearize gravity, the consistency conditions of the light-front constraints, as in Eq. \eqref{eq:multeq} in the scalar case, are again first-order radial equations for the multipliers, which by Hamilton's equations are the velocities $\pdu A_A$ and $\pdu h_{AB}$. They read
\begin{align}
\label{eq:multM}
2\,\pdr F_{uA}&=\pdr F_{rA}+\partial_AF_{ur}+\frac{1}{r^2}\,D^BF_{BA}\,,\\
\label{eq:multG}
2\,\pdr\pdu\chi_{zz}&=\pdr^2\chi_{zz}-\frac2r\Big(D_zD_zh_{ur}-\pdr D_zh_{uz}\Big)\,,
\end{align}
where $F_{uA}=\pdu A_A-\partial_AA_u$, and where Eq. \eqref{eq:multG} is written in the gauge $h_{rr}=h_{rA}=0$.\footnote{After gauge fixing, the residual gauge freedom still contains the supertranslations, and the news $N_{zz}$ is invariant under linearized diffeomorphisms that preserve the metric falloffs at large $r$. So the identification $N_{zz} \os \nu_{zz}$ does not depend on the gauge.} Compared with Eq. \eqref{eq:multeq}, the angular Laplacian of the field is replaced by terms that contain the Coulombic components $F_{ur}$, $F_{AB}$ and $h_{ur}$, $h_{uA}$. These are not independent data. They are determined along the generators of the null cone by the first-class constraints and by the Bianchi identity, up to their values at the inner end (Appendix~\ref{app:radial}). The solutions therefore have the form of Eqs. \eqref{eq:lam-out}, \eqref{eq:lam-in}, and on the falloff classes of Appendix~\ref{app:radial}
\begin{align}
\label{eq:Nc12}
F^{(0)}_{uA}\os \nu_A\,,\qquad N_{AB}\os \nu_{AB}\,,
\end{align}
where $F^{(0)}_{uA}=N_A-\partial_AA^{(0)}_u$ is the leading coefficient of $F_{uA}$. In the class $A_u=O(r^{-1})$ this is the news $N_A$. That class is preserved by the gauge transformations whose parameter is independent of $u$ at leading order, under which $N_A$ and $\Delta A^{(0)}_A$ are invariant. In general the gauge-invariant statement is the one for $F^{(0)}_{uA}$, whose integral over $u$ is the velocity kick of a test charge \cite{Bieri_2013}.

The discussion of Sec.~\ref{sec:inner} applies without change. On an exterior cone the free functions are equivalent to $F_{uA}$ and $\pdu\chi_{AB}$ on the world tube \cite{MadlerWinicour2016}. On a complete cone they are fixed by regularity \cite{MadlerWinicour2016,ChoquetBruhatChruscielMartinGarcia2011}. For Maxwell theory we find
\begin{align}
\label{eq:vertexM}
N_A\os\half\int_0^\infty\!\dd r\,\Big(\partial_AF_{ur}+\frac{1}{r^2}\,D^BF_{BA}\Big)\,,
\end{align}
with $F_{ur}$ and $F_{AB}$ given in terms of the cone datum $F_{rA}$ by Eq.~\eqref{eq:app-MaxwellCoulomb}. The corresponding expression for linearized gravity requires $h_{ur}$ and $h_{uA}$ on the complete cone in terms of the shear, i.e., the solution of the radial equations of Appendix~\ref{app:radial} with a regular vertex. 

In contrast to the scalar field, for Maxwell theory and linearized Einstein gravity a cut carries a Coulombic datum in addition to the radiative one: the charge aspect $\Cdat\equiv\lim_{r\to\infty}r^2F_{ur}$ and the mass aspect $\mdat$ (in gravity), defined in Eq.~\eqref{eq:app-class} and equal to twice the Bondi mass aspect in Bondi gauge. Their evolution is tied to the news by the leading parts of the constraints,
\begin{align}
\label{eq:transfer}
\pdu\Cdat=D^AN_A\,,\qquad \pdu\mdat=\half\,D^AD^BN_{AB}\,,
\end{align}
which are the Maxwell equation at $\scrip$ used in \cite{Bieri_2013,HMPS2014} and the linearized Bondi mass-loss formula \cite{BondiVanDerBurgMetzner1962,Sachs1962,MadlerWinicour2016}. At this point, we highlight one structural difference between the two theories. In linearized gravity the leading part of the constraints contains in addition an equation without derivative with respect to $u$, $h^{(0)}_{uA}=\half D^BC_{AB}$ in the gauge of Eq.~\eqref{eq:app-class}, Appendix~\ref{app:radial}. It ties a Coulombic component to the shear on each cone separately, and it has no counterpart in Maxwell theory. The latter and all other statements about gravity made here concern the linearized theory at leading order in $1/r$.

\subsection{Boundary terms, flux and memory}
\label{sec:corner}
The kernel generators, $\Phi[\epsilon/r], \Phi^z[\epsilon_z], \Phi^{zz}[r\epsilon_{zz}]$, and the total Hamiltonian $H_T$ are not differentiable functionals of the cone data, and their boundary terms carry the physical content of the kernel. To state them for all three fields at once we introduce the pairing on the sphere
\begin{align}
\label{eq:pair}
\mathfrak p(\epsilon,q)\equiv
\begin{cases}
\gzz\,\epsilon\,\phi_1\,,\\[2pt]
\epsilon_z\,A^{(0)}_{\zb}+\epsilon_{\zb}\,A^{(0)}_z\,,\\[2pt]
\tfrac{\gzzi}{2}\big(\epsilon_{zz}\,C_{\zb\zb}+\epsilon_{\zb\zb}\,C_{zz}\big)\,,
\end{cases}
\end{align}
for the scalar, the Maxwell and the gravitational field respectively. As introduced above, $q$ denotes the radiative datum on a cut of $\scrip$ and is replaced by $\hat q(r)$ at finite $r$. Then, the variation of the light-front constraints $G[\epsilon]$ smeared with their kernel yields
\begin{align}
\label{eq:dG}
\delta G[\epsilon]=(\text{bulk})-\oint\dd^2z\,\big[\mathfrak p(\epsilon,\delta\hat q)\big]_{\rin}^{\infty}\,.
\end{align}
The term at the cut is the variation of the corner charge
\begin{align}
\label{eq:Qsoft}
\Qsoft[\epsilon]\equiv\oint\dd^2z\;\mathfrak p(\epsilon,q)\,,
\end{align}
which is the soft charge of \cite{GonzalezLabrinMiskovic2023,GonzalezLabrinMiskovic2025,DordevicMiskovic2026,CampigliaCoitoMizera2018}. The total Hamiltonian has a boundary term of the same form,
\begin{align}
\label{eq:dH}
\delta H_T\os(\text{bulk})-\oint\dd^2z\;\mathfrak p(N,\delta q)-(\text{term at }\rin)\,,
\end{align}
namely Eq. \eqref{eq:dG} with the smearing $\epsilon$ replaced by the news (for Maxwell theory in the class $A_u=O(r^{-1})$). The term at $\rin$ vanishes on a complete cone, and on an exterior cone if the field on $\Gamma$ is prescribed.

On an exterior cone, the boundary term in Eq. \eqref{eq:dH} cannot be removed by adding a function of the cone data to $H_T$ as, by Eq. \eqref{eq:Nc} and Eq. \eqref{eq:Nc12}, the news is not such a function but rather the free part of the multiplier. On a complete cone this argument does not apply, since the news in this case is indeed a functional of the cone data, Eqs. \eqref{eq:vertex} and \eqref{eq:vertexM}, and no free function remains. The boundary term is nevertheless not the variation of a functional, because $\delta N\wedge\delta q\neq0$ when $N$ depends on the data in the interior of the cone. The failure of $H_T$ to be differentiable is thus not a defect of the formulation. Instead, in both cases the cone is an open system and Eq. \eqref{eq:dH} is the flux through its outer boundary in the same sense in which a Hamiltonian fails to exist when symplectic flux escapes through a cut of $\scrip$ \cite{WaldZoupas2000}.

For a smearing $\epsilon(z,\zb)$ that is the same on all cones, the corner charge changes at the rate
\begin{align}
\label{eq:rate}
\pdu\Qsoft[\epsilon]=\oint\dd^2z\;\mathfrak p(\epsilon,N)\,,
\end{align}
which is, up to its sign, the boundary term of Eq. \eqref{eq:dH} evaluated on the kernel shift $\delta q=\epsilon$. Integrated between two cones this gives
\begin{align}
\label{eq:balance}
\Delta\Qsoft[\epsilon]&=\oint\dd^2z\;\mathfrak p(\epsilon,\Delta q)\,,\notag\\
\Delta q&=\int_{u_1}^{u_2}\!\dd u\,N\os\int_{u_1}^{u_2}\!\dd u\,\nu(u,z,\zb)\,,
\end{align}
where $\nu(u,z,\zb)$ is the free part of the multiplier, cf. Eqs. \eqref{eq:Nc} and \eqref{eq:Nc12}. If the news vanishes on both cuts, $\Delta q$ is the memory, i.e., the lasting displacement of test masses for $\Delta C_{AB}$ \cite{ZeldovichPolnarev1974,BraginskyThorne1987,Christodoulou1991}, the velocity kick of a test charge for $\Delta A^{(0)}_A$ \cite{Bieri_2013}, and the momentum transferred to a scalar test charge for $\Delta\phi_1$ \cite{TolishWald2014}. In the canonical description on the cone the memory is therefore the retarded-time integral of the free part of the multiplier, and the change of the corner charge is the memory smeared with $\epsilon$. Integrating \eqref{eq:transfer} gives its imprint on the Coulombic data via
\begin{align}
\label{eq:imprint}
\Delta\Cdat=D^A\Delta A^{(0)}_A\,,\qquad \Delta\mdat=\half\,D^AD^B\Delta C_{AB}\,.
\end{align}
Since the divergences annihilate the curl part of $\Delta A^{(0)}_A$ and its analogue in $\Delta C_{AB}$, the Coulombic data register only the gradient (electric) part of the memory, whereas $\Delta\Qsoft[\epsilon]$ pairs with both parts.

\subsection{The symplectic form on the cone}
\label{sec:proper}
So far the corner charge $\Qsoft[\epsilon]$ has appeared only through variations, as the boundary term of $G[\epsilon]$, Eq. \eqref{eq:dG}, and through its change between two cuts, Eq. \eqref{eq:balance}. In the literature it is in addition interpreted as the generator of a new asymptotic symmetry \cite{GonzalezLabrinMiskovic2023,GonzalezLabrinMiskovic2025,DordevicMiskovic2026}. In the following, we analyze this latter claim in more detail.

Whether a function on phase space generates a transformation is decided by the symplectic form, which for the cone is\footnote{We denote $\delta_1,\delta_2$ two independent variaions of the canonical data on $\Nu$, similar to \cite{WaldZoupas2000}.}
\begin{align}
\label{eq:omega}
\omega(\delta_1,\delta_2)\equiv\int\dd r\,\dd^2z\sum_I\big(\delta_1\varphi_I\,\delta_2\pi^I-\delta_2\varphi_I\,\delta_1\pi^I\big)\,.
\end{align}
Then, a function $F$ generates the transformation $X$ if $\delta F=\omega(X,\delta)$ for every variation $\delta$ tangent to the phase space, i.e., if the flow X is a Hamiltonian vector field of $F$. We call the function $F$ for which such an $X$ exists a \textit{proper observable} (to be in congruence with the jargon of \cite{AndradeSilvaSpeziale2026}). Starting with the scalar field, on the constraint surface of $\phi$, Eq. \eqref{eq:omega} becomes
\begin{align}
\label{eq:omegaN}
\omega(\delta_1,\delta_2)\approx\int\dd r\,\dd^2z\;\gzz\big(\delta_1\psi\,\pdr\delta_2\psi-\delta_2\psi\,\pdr\delta_1\psi\big)\,,
\end{align}
and for a transformation $X$ with component $X_\psi$
\begin{align}
\label{eq:omegaX}
\omega(X,\delta)\approx{}&\oint\dd^2z\,\gzz\,\big[X_\psi\,\delta\psi\big]_{\rin}^{\infty}\notag\\
&-2\!\int\dd r\,\dd^2z\;\gzz\,\delta\psi\;\pdr X_\psi\,.
\end{align}
It follows that the kernel direction $X_\psi=\epsilon(z,\zb)$ is paired with the two ends of the cone generators only, and it is generated by
\begin{align}
\label{eq:Fc}
F_\epsilon=\oint\dd^2z\,\gzz\,\epsilon\,\big(\phi_1-\psi\,|_{\rin}\big)\,,
\end{align}
the difference of the two end values. Eq. \eqref{eq:Fc} corresponds to the value of $G[\epsilon]$ completed by both boundary terms of Eq. \eqref{eq:dG}. It presupposes that the uniform shift $\delta \psi$ is tangent to the phase space, which is the case on an exterior cone with no condition imposed on $\Gamma$. The difference in Eq. \eqref{eq:Fc} is taken on one cone, at fixed $u$, between the cut and the inner end. It must be distinguished from the change $\Delta\Qsoft[\epsilon]$ between two cuts, Eq. \eqref{eq:balance}, which is the memory. The latter is not a function of the data on a single cone, since it depends on the free part $\nu$ of the multiplier over the whole interval of retarded time.

For the corner charge $\Qsoft[\epsilon]=\oint\dd^2z\,\gzz\,\epsilon\,\phi_1$ to fit the above definition would thus require $\pdr X_\psi=0$ together with $X_\psi=\epsilon$ at the cut and $X_\psi=0$ at the inner end. As no such transformation exists, the corner charge on a single cut is not a proper observable and, in particular, generates no transformation on the cone. 

If, instead of the uniform shift, we consider a shift with a radial profile, e.g. for the complete cone ($\psi=0$ at $r=0$), $X_\psi=\epsilon\,\chi(r)$ with $\chi(\rin)=0$ and $\chi\to1$ at the cut, is tangent in every setting and is generated by
\begin{align}
\label{eq:Fchi}
F_{\epsilon,\chi}=\oint\dd^2z\,\gzz\,\epsilon\,\Big(\phi_1-2\!\int_{\rin}^\infty\!\dd r\,\chi'(r)\,\psi\Big)\,.
\end{align}
The same holds for Maxwell theory and linearized gravity, namely for the transformation $\delta_\epsilon$ generated by $G[\epsilon]$ one finds $\omega(\delta_\epsilon,\delta)=\oint\dd^2z\,[\mathfrak p(\epsilon,\delta\hat q)]_{\rin}^{\infty}$. 

Thus, any function that generates a shift of the radiative datum must contain more than the corner term. For the uniform shift, it involves the inner end of the generators on equal footing with the cut, Eq.~\eqref{eq:Fc}. For a shift with a radial profile it involves the field in the interior of the cone, Eq.~\eqref{eq:Fchi}. The corner charge $\Qsoft[\epsilon]$ at the cut alone generates no transformation that is tangent to the phase space.\footnote{If the field at the inner end is fixed, $\Qsoft[\epsilon]$ is, up to a constant, the limit of the generators \eqref{eq:Fchi} for profiles $\chi$ whose derivative concentrates at the radius $\rin$. The corresponding transformations tend to the uniform shift at all $r>\rin$ but their limit is not tangent to the phase space. On a complete cone it is $\delta\phi=\epsilon/r$, which is singular at the vertex.}

With this result at hand, the canonical analysis of the null cone leaves us with the following conclusion:
\begin{itemize}
\item[(i)] The part of the multiplier that the constraint algorithm leaves undetermined is the news, Eqs.~\eqref{eq:Nc} and \eqref{eq:Nc12}. It is free only on the exterior part of a cone, where it encodes the interior, and it is determined by the data on a complete regular cone, Eqs.~\eqref{eq:vertex} and \eqref{eq:vertexM}. 
\item[(ii)] The boundary term that obstructs the differentiability of the total Hamiltonian is the news, that is, the free part of the multiplier of (i), paired with the variation of the radiative datum, Eq.~\eqref{eq:dH}. It is the flux through the cut of $\scrip$.
\item[(iii)] The same function determines the memory. Evaluated on the kernel shift $\delta q=\epsilon$, the flux term is the rate of change of the corner charge, Eq.~\eqref{eq:rate}. Integrated between two cuts on which the news vanishes, it gives the memory smeared with $\epsilon$, Eq.~\eqref{eq:balance}: the memory is the retarded-time integral of the free part of the multiplier. The change of the Coulombic data is given by the electric part of the memory alone, Eq.~\eqref{eq:imprint}.
\end{itemize}

\section{The phase space and its symplectic form at null infinity}
\label{sec:scri}
Let us now demonstrate that the Hamiltonian analysis on the cone and the radiative phase space at null infinity are one structure seen from two sides. On the cone, the news is the free part of the multiplier of the light-front constraint, along its kernel, and the total Hamiltonian fails to be differentiable by a boundary term at the outer end of the cone. We demonstrate that this boundary term, integrated over retarded time, is the symplectic potential of the radiative phase space. The symplectic form on the cone is not conserved, and what is lost through its outer boundary is exactly the symplectic form at null infinity, Eq.~\eqref{eq:bridge}. A point of the radiative phase space thus encompasses the history of the free multiplier, and the multiplier that is ``gauge-like'' (undetermined) on a single cone embodies physical radiation once the family of cones is considered. 

We further show that the corner charge $\Qsoft$ on a single cut is a proper observable in neither description. Its difference between two cuts, the memory, is a proper observable on the part of null infinity between them, where it generates the uniform shift of the radiative data and is therefore not central. Upon explicit computations it is then shown that the charge of an asymptotic symmetry and the corner charge change by opposite amounts so that the flux of the charge is the electric part of the memory. The memory therefore follows from the constraint structure and from the cone being an open system, without invoking the asymptotic symmetry.

We start by introducing the general concept of radiative phase space at null infinity $\scrip$. For reviews of the construction and of its relation to the infrared sectors see \cite{Ashtekar2014,AshtekarCampigliaLaddha2018,strominger2018lecturesinfraredstructuregravity}.

\subsection{The radiative phase space}
\label{sec:AS}
A point of the radiative phase space is a history of the radiative datum on $\scrip$, i.e., a function $q(u,z,\zb)$ with $q\in\{\phi_1,A^{(0)}_A,C_{AB}\}$ \cite{AshtekarStreubel1981,Ashtekar1987,Ashtekar2014}. Since $\scrip$ is affinely parametrized by $u$, the news $N=\pdu q$ encompasses the derivative of the datum along the generators of $\scrip$. 

We consider the part of $\scrip$ between two cuts $S_{u_1}$ and $S_{u_2}$, on which the symplectic form reads
\begin{align}
\label{eq:Oscri}
\Omega(\delta_1,\delta_2)\equiv\int_{u_1}^{u_2}\!\!\dd u\oint\dd^2z\,\big[&\mathfrak p(\delta_1q,\pdu\delta_2q)\notag\\
&-\mathfrak p(\delta_2q,\pdu\delta_1q)\big]\,,
\end{align}
with the pairing $\mathfrak p$ of Eq.~\eqref{eq:pair}, which is symmetric in its two arguments. For the Lagrangians of Sec.~\ref{sec:leaf} this is the form of \cite{AshtekarStreubel1981} (for gravity see \cite{Ashtekar2014}, \cite{HMPS2014,strominger2018lecturesinfraredstructuregravity} for Maxwell, both up to a theory-specific prefactor). The order of the entries in Eq.~\eqref{eq:Oscri} is that of Eq.~\eqref{eq:omega}, with the field in the first place. On variations that vanish at both ends, Eq.~\eqref{eq:Oscri} is inverted by
\begin{align}
\label{eq:brscri}
\{\phi_1(u,z,\zb),N_\phi(u',z',\zb')\}=\frac{\gzzi}{2}\,\delta(u-u')\,\delta^2(z-z')
\end{align}
for the scalar field, and by the corresponding expressions for the other two fields \cite{HMPS2014,Strominger2014BMS,CampigliaFreidelHopfmullerSoni2019}. It is to be emphasized that Eq.~\eqref{eq:brscri} does not extend to variations with different values at the two ends \cite{HMPS2014,HeLysovMitraStrominger2015,AndradeSilvaSpeziale2026}. It thus neither determines the bracket of the part of $q$ that does not depend on $u$ nor that of the end values. The construction thus fixes the radiative modes of non-zero frequency and leaves the status of the zero mode open.

Formally, the radiative phase space on the part of $\scrip$ between the cuts $S_{u_1}$ and $S_{u_2}$ is the pair $(\Gamma_{[u_1,u_2]},\Omega)$, where
\begin{align}
\label{eq:Gamma-def}
\Gamma_{[u_1,u_2]}\equiv\big\{\,q(u,z,\zb)\ &\text{smooth on}\ [u_1,u_2]\times S^2\,,\notag\\ &q\in\{\phi_1,A^{(0)}_A,C_{AB}\}\,\big\}\,,
\end{align}
with $C_{AB}$ symmetric and trace-free with respect to $\gamma_{AB}$, and $\Omega$ is the two-form Eq. \eqref{eq:Oscri} on variations $\delta q$ tangent to $\Gamma_{[u_1,u_2]}$. No condition is imposed on $q$ at the two cuts. On the whole of $\scrip$ the phase space is
\begin{align}
\label{eq:Gamma-scri}
\Gamma_{\scrip}\equiv\big\{\,&q(u,z,\zb)\ \big|\ q\to q_\pm(z,\zb)\,, \notag\\& \pdu q=\order{|u|^{-1-\kappa}}\ \text{for}\ u\to\pm\infty\,\big\}\,,
\end{align}
with $\kappa>0$, and $\Omega$ is Eq.~\eqref{eq:Oscri} with $u_{1,2}\to\mp\infty$. In both cases $\Omega$ is closed, since it does not depend on $q$, and it has no kernel: $\Omega(X,\delta)=0$ for all $\delta q$ implies $\pdu X=0$ in the interior and $X=0$ at the ends. It is, however, only weakly non-degenerate, so that not every functional on $\Gamma$ generates a transformation.

Two properties of this phase space are of key relevance for this section. First, the radiative datum is free. No constraint restricts $q$ on $\scrip$, and it carries the radiative degrees of freedom of the field, one function of $(u,z,\zb)$ for the scalar field and two for the Maxwell field and for gravity. On the cone, in contrast, the data are subject to the constraints of Sec.~\ref{sec:leaf}, and the news enters only through the multiplier. Second, the phase space is defined on $\scrip$ alone, without reference to a hypersurface extending into the interior. Its symplectic form is the flux of the conserved symplectic current of the theory through $\scrip$, i.e., the symplectic form of the field in the limit in which the hypersurface on which it is evaluated is $\scrip$ itself \cite{AshtekarStreubel1981,Ashtekar2014}.

In the phase space picture, gauge transformations and the diffeomorphisms that preserve the falloff classes of Appendix~\ref{app:radial} have parameters $\lambda(z,\zb)$ and $f(z,\zb)$ that do not depend on $u$ at leading order \cite{HMPS2014,strominger2018lecturesinfraredstructuregravity,Sachs1962}. In the linearized theory they act as
\begin{align}
\label{eq:sym}
\delta_\lambda A^{(0)}_A&=\partial_A\lambda\,,\notag\\
\delta_fC_{AB}&=-\big(2D_AD_B-\gamma_{AB}D^2\big)f\,,
\end{align}
that is, as a shift of the radiative datum that is the same on all cuts and has electric parity. The news and the memory are invariant \cite{HMPS2014,HeLysovMitraStrominger2015}.
The associated charges on a cut are the Coulombic data smeared with the parameters,
\begin{align}
\label{eq:charges}
Q[\lambda]=\oint\dd^2z\,\gzz\,\lambda\,\Cdat\,,\qquad Q[\xi_f]=2\oint\dd^2z\,\gzz\,f\,\mdat\,,
\end{align}
and their change between two cuts follows from Eq.~\eqref{eq:transfer} \cite{HMPS2014,HeLysovMitraStrominger2015,Strominger2014BMS,WaldZoupas2000}. The normalization of $Q[\xi_f]$ is the one that results from $\delta Q=\omega(\delta_\xi,\delta)$ on the cone, see Appendix~\ref{app:charge}.

\subsection{From the cone to null infinity}
\label{sec:bridge}
The two descriptions are, in core, related by two statements. The first identifies elements of the radiative phase space, i.e., the individual histories $q(u,z,\zb)$, in terms of cone quantities. By Eqs.~\eqref{eq:Nc} and \eqref{eq:Nc12},
\begin{align}
\label{eq:history}
q(u,z,\zb)\os q(u_1,z,\zb)+\int_{u_1}^{u}\!\dd u'\,\nu(u',z,\zb)\,,
\end{align}
where $q(u_1)=\hat q\,|_{r\to\infty}$ is the outer end value of the data on the first cone and $\nu$ is the free part of the multiplier. A point of the radiative phase space on $[u_1,u_2]$ is therefore the history of the function that the constraint algorithm on the cone leaves undetermined, together with one end value of the cone data. On an exterior cone every history is realized, since $\nu$ is free. On a complete cone the history is a functional of the data on the first cone, Eqs.~\eqref{eq:vertex} and \eqref{eq:vertexM}, in accordance with the fact that $\scrip$ to the future of $S_{u_1}$ lies in its domain of dependence.

The second statement relates the symplectic forms. As aforementioned, the form $\omega$ of the cone, Eq.~\eqref{eq:omega}, is not conserved under the evolution in $u$. For any Hamiltonian whose variation contains a boundary term, the rate of change of the symplectic form is the antisymmetrized variation of that boundary term (Appendix~\ref{app:flux}). With Eq.~\eqref{eq:dH} this gives, for two solutions of the linearized equations,
\begin{align}
\label{eq:domega}
\frac{\dd}{\dd u}\,\omega(\delta_1,\delta_2)\os{}&\oint\dd^2z\,\big[\mathfrak p(\delta_1N,\delta_2q)-\mathfrak p(\delta_2N,\delta_1q)\big]\notag\\
&-(\text{term at }\rin)\,.
\end{align}
Integrating between two cones we obtain
\begin{align}
\label{eq:bridge}
\omega_{u_2}+\Omega=\omega_{u_1}-\mathcal F_{\rm in}\,,
\end{align}
where $\omega_{u}$ is the form on $\Nu$, $\Omega$ is the form Eq. \eqref{eq:Oscri} on the part of $\scrip$ between the two cuts, and $\mathcal F_{\rm in}$ is the flux through the world tube between the two cones, which vanishes on complete cones and if the field on $\Gamma$ is prescribed.

Effectively, Eq.~\eqref{eq:bridge} establishes the conservation of the symplectic current through the closed surface formed by the two cones, i.e., the part of $\scrip$ between them and the world tube (to be compared to \cite{WaldZoupas2000}). In light of the previous section, one can understand the boundary term that prevents $H_T$ from being differentiable in the Dirac analysis on the cone, integrated over $u$, as the symplectic potential of the radiative phase space. The form \eqref{eq:Oscri} is then exactly the amount by which the form of the cone fails to be conserved. The radiative phase space is thus not an independent input. It is what a family of cones loses through its outer boundary. A closed system is built from the cone $\mathcal N_{u_2}$ together with the part of $\scrip$ to its past, which is the surface employed in \cite{NagarajanGoldberg1985}.

From Eq.~\eqref{eq:bridge} we can further deduce the blindness of the canonical structure of a single cone with respect to the radiative phase space: Consider on an exterior cone a variation $\delta_1$ that vanishes on $\mathcal N_{u_1}$ and is different from zero at later times. One particular instance would be, for example, radiation that leaves the world tube after $u_1$. Then $\omega_{u_1}(\delta_1,\delta)=0$ for all $\delta$, whereas $\Omega(\delta_1,\delta)\neq0$ in general, in accordance with Eq.~\eqref{eq:bridge}, in which $\mathcal F_{\rm in}$ does not vanish. 
In other words, the form on $\mathcal N_{u_1}$ does not register a variation of the solution that is supported to the future of the cone, although such a variation is a non-trivial tangent vector of the radiative phase space. Every variation of the news history after $u_1$ therefore lies in the kernel of $\omega_{u_1}$. A degeneracy of this kind is noted in \cite{GonzalezLabrinMiskovic2025}, where it is removed by requiring the parameters of the transformations to be independent of $u$. In Eq.~\eqref{eq:bridge} the dependence on $u$ that is excluded in this way is retained as the news history with $\Omega$ being its symplectic form.

\subsection{One structure along two null directions}
\label{sec:mirror}
The cone and $\scrip$ are both null surfaces, and on the constraint surface the two forms have the same structure. While Eq.~\eqref{eq:omegaN} pairs the field with its derivative along the generators of the cone, Eq.~\eqref{eq:Oscri} pair it with its derivative along the generators of $\scrip$. For a transformation $X$ of the history, $\delta q=X(u,z,\zb)$, we have, in analogy with Eq.~\eqref{eq:omegaX},
\begin{align}
\label{eq:OX}
\Omega(X,\delta)={}&\oint\dd^2z\,\big[\mathfrak p(X,\delta q)\big]_{u_1}^{u_2}\notag\\
&-2\!\int_{u_1}^{u_2}\!\!\dd u\oint\dd^2z\;\mathfrak p(\pdu X,\delta q)\,.
\end{align}

Considering now the shift that is the same on all cuts, $X=\epsilon(z,\zb)$, it is paired with the two end values only, and is generated by
\begin{align}
\label{eq:Mgen}
\Delta\Qsoft[\epsilon]=\oint\dd^2z\;\mathfrak p\big(\epsilon,q(u_2)-q(u_1)\big)\,,
\end{align}
which is the left-hand side of the balance law \eqref{eq:balance}. If the news vanishes on the two cuts, this is the memory smeared with $\epsilon$. The memory is therefore a proper observable of the radiative phase space, and the transformation it generates is the uniform shift of the radiative datum. Similar to the cone perspective, the value on a single cut, $\Qsoft[\epsilon]$ at $u_0$, would require $\pdu X=-\half\epsilon\,\delta(u-u_0)$ together with $X=0$ on both end cuts. Since those establish contradicting conditions, no transformation can satisfy the necessary property and the corner charge on a single cut is not a proper observable at $\scrip$ either.

More generally, a linear function of the history,
\begin{align}
F={}&\int_{u_1}^{u_2}\!\!\dd u\oint\dd^2z\;\mathfrak p(\lambda,q)\notag\\
&+\oint\dd^2z\,\big[\mathfrak p\big(a_2,q(u_2)\big)-\mathfrak p\big(a_1,q(u_1)\big)\big]\,,
\end{align}
with smearings $\lambda(u,z,\zb)$ and $a_{1,2}(z,\zb)$, is generated by a transformation $X$ with $\pdu X=-\half\lambda$ and $X(u_{1,2})=a_{1,2}$, if and only if
\begin{align}
\label{eq:dual}
a_2-a_1=-\half\int_{u_1}^{u_2}\!\!\dd u\,\lambda\,.
\end{align}
The memory is thus not central. It fails to commute with every proper observable for which the integral in Eq.~\eqref{eq:dual} is different from zero where each of these involves the field in the interior of the interval together with the end values. An example of a function that violates Eq.~\eqref{eq:dual} is the subleading memory of the scalar field, that is, the change of the coefficient $\phi_2$ between two cuts. From $\pdu\phi_2=-\half D^2\phi_1$ one has $\oint\dd^2z\,\gzz\,\epsilon\,\Delta\phi_2=-\half\int_{u_1}^{u_2}\dd u\oint\dd^2z\,\gzz\,(D^2\epsilon)\,\phi_1$, which is of the above form with $\lambda=-\half D^2\epsilon$ and $a_{1,2}=0$. In contrast to the leading memory, the subleading memory is therefore not a proper observable by itself, and becomes one only after end values with $a_2-a_1=\tfrac14(u_2-u_1)D^2\epsilon$ are added. The same conclusion applies to all theories with memory. Eq.~\eqref{eq:dual} is the counterpart, for a finite part of $\scrip$ with free ends, of the condition derived in \cite{AndradeSilvaSpeziale2026} for the whole of $\scrip$ with the boundary conditions stated above. There it follows from Dirac brackets, here it follows directly from the symplectic form \eqref{eq:Oscri}, which suffices to decide which functionals are proper observables and which transformations they generate. What the symplectic form does not provide in closed form is the bracket of two arbitrary proper observables on the finite part, whose construction is posed as an open problem in \cite{AndradeSilvaSpeziale2026}.

The correspondence between the phase space and the cone treatment is summarized in Table~\ref{tab:mirror}. The cut $S_u$ is the corner that the two surfaces, $\scrip$ and a null cone $\Nu$, share while the datum $q(u)=\hat q\,|_{r\to\infty}$ corresponds simultaneously to the outer end value of the field on the cone as well as to the value of the history at retarded time $u$.

\begin{table*}[t]
\caption{The canonical structure on an outgoing cone and on the part of $\scrip$ between two cuts. In the left column $\hat q$ stands for the rescaled fields of Eq.~\eqref{eq:qhat} and the statements refer to an exterior cone with no condition on $\Gamma$.}
\label{tab:mirror}
\renewcommand{\arraystretch}{1.5}
\begin{ruledtabular}
\begin{tabular}{lcc}
 & cone $\Nu$ & null infinity\\\hline
parameter along the generators & $r\in(\rin,\infty)$ & $u\in(u_1,u_2)$\\
field on the surface & $\hat q(r,z,\zb)$ at fixed $u$ & $q(u,z,\zb)$\\
symplectic form pairs & $\delta\hat q$ with $\pdr\delta\hat q$ & $\delta q$ with $\pdu\delta q$\\
kernel of the bulk part & $\delta\hat q=\epsilon(z,\zb)$ & $\delta q=\epsilon(z,\zb)$\\
its generator & $\oint\dd^2z\,\mathfrak p\big(\epsilon,q-\hat q\,|_{\rin}\big)$ & $\oint\dd^2z\,\mathfrak p\big(\epsilon,q(u_2)-q(u_1)\big)$\\
not a proper observable & $\Qsoft[\epsilon]$ on the cut & $\Qsoft[\epsilon]$ on a single cut\\
ends of the generators & vertex or world tube; cut of $\scrip$ & two cuts, or $i^0$ and $i^+$\\
transverse derivative & $\pdu\hat q$: multiplier, free part is the news & not part of the description
\end{tabular}
\end{ruledtabular}
\end{table*}

\subsection{Symmetries and charges}
\label{sec:roles}
As a final conceptual bridge, let us now investigate the role of the symmetry charges. 
The transformations \eqref{eq:sym} are uniform shifts with $\epsilon_A=\partial_A\lambda$ and $\epsilon_{AB}=\delta_fC_{AB}$. Inserting these into Eq.~\eqref{eq:balance} and integrating by parts on the sphere, the imprint \eqref{eq:imprint} gives
\begin{align}
\label{eq:conserved}
\pdu\big(Q[\lambda]+\Qsoft[\partial\lambda]\big)=0\,,\quad \pdu\big(Q[\xi_f]+\Qsoft[\delta_fC]\big)=0\,.
\end{align}
The charge of the asymptotic symmetry and the corner charge smeared with the corresponding electric shift change by opposite amounts. By Eq.~\eqref{eq:Mgen}, the generator of the transformations \eqref{eq:sym} on the radiative phase space is therefore $-\Delta Q[\lambda]$ and $-\Delta Q[\xi_f]$, that is, the flux of the charge, which is the electric part of the memory. This reproduces, from the corner terms of the cone, the soft part of the charges of \cite{HMPS2014,HeLysovMitraStrominger2015} and the momentum map of \cite{RielloSchiavina2024}. On the cone, the same transformations act on the corner charge through Eq.~\eqref{eq:sym} as $\delta_\lambda\Qsoft[\epsilon]=-\oint\dd^2z\,\gzz\,\lambda\,D^A\epsilon_A$ and $\delta_f\Qsoft[\epsilon]=-\oint\dd^2z\,\gzz\,f\,D^AD^B\epsilon_{AB}$. In both descriptions the symmetry shifts the datum on which the memory is recorded and does not change the memory. A uniform shift of magnetic parity is not of the form \eqref{eq:sym}. It is generated by the magnetic part of Eq.~\eqref{eq:Mgen}, which no charge \eqref{eq:charges} registers.

The second relation in Eq.~\eqref{eq:conserved} holds in the linearized theory, in which the flux of the supertranslation charge is linear in the news. In particular the linearized Bondi mass, $f=1$, is conserved. In general relativity the mass-loss formula contains in addition a term quadratic in the news \cite{BondiVanDerBurgMetzner1962,Sachs1962}, and Eq.~\eqref{eq:conserved} accounts only for the part of the balance law of the supertranslation charge that is linear in the news \cite{Strominger2014BMS,HeLysovMitraStrominger2015}. Superrotations are excluded by the falloff class \eqref{eq:app-class} and are not considered.

\subsection{Unifying canonical approaches}
Let us summarize our findings so far. We established the correspondence between \textit{news} associated with the radiative degree of freedom and the free part of the constraint multiplier on a null cone, $N(u,z,\zb)\os \nu(u,z,\zb)$, which corresponds to a point in the radiative phase space of null infinity $\scrip$, Eq.~\eqref{eq:history}. Concretely, the latter describes the history of the free part of the multiplier of the cone analysis together with one end value of the cone data, Eq.~\eqref{eq:history}.

The \emph{memory} between cuts on which the news vanishes is then defined as $\Delta q=\int\dd u\,N$ which inherits the dependency on the free part of the multiplier. According to our identification, the memory embodies the change of the corner charge, Eq.~\eqref{eq:balance}, and the generator of the uniform shift at $\scrip$, Eq.~\eqref{eq:Mgen}. This corresponds to the infrared charge, i.e., the proper observable that is not central. 
The symplectic form of the radiative phase space at null infinity with respect to which the memory generates this shift originates on the cone. Its potential is the boundary term that prevents the total Hamiltonian from being differentiable, Eq.~\eqref{eq:dH}, integrated over retarded time. The form itself represents the amount by which the symplectic form of the cone fails to be conserved, Eq.~\eqref{eq:bridge}. The same boundary term thus accounts for both roles of the memory: at fixed $u$ it gives the rate of change of the corner charge, Eq.~\eqref{eq:rate}, and integrated over $u$ it gives the structure in which the memory acts as a generator.

Connecting to symmetries, we identify the electric part of the \emph{uniform shift} $\delta q=\epsilon(z,\zb)$ as the direction in which the asymptotic symmetries act, where the coordinate along it is the Goldstone mode corresponding to the value of $q$ on one cut. Their charges and the corresponding corner charges change by opposite amounts, Eq.~\eqref{eq:conserved}, so that the flux of the charge is the electric part of the memory. The symmetry acts on the datum that records the memory while leaving the memory itself unchanged.

Finally, with the above bridges we can meaningfully classify the term \emph{zero mode} that is prominently used in the null-cone literature. In both descriptions the symplectic form pairs the field with its derivative along the generators of a null surface, Eqs.~\eqref{eq:omegaN} and \eqref{eq:Oscri}. A zero mode in the strict sense is an element of the kernel of this derivative, i.e., a shift of the field that is uniform along the generators: $\delta(r\phi)=\epsilon(z,\zb)$ on the cone and $\delta q=\epsilon(z,\zb)$ at $\scrip$ in the scalar examples. The zero mode thus establishes a direction in phase space, and since the symplectic form contains no local quantity conjugate to it, it is generated by the difference of the field between the two ends of the generators of the cone. At $\scrip$ this difference corresponds to the memory, Eq.~\eqref{eq:Mgen}. Thus, in short, the zero mode is the uniform shift, the memory is its generator, the datum on a cut is its coordinate, and the function left undetermined on the cone is the news. The following objects are also named ``zero modes'' in literature but are distinct from this direction: The first is the constraint smeared with the kernel, $G[\epsilon]$, which is the first-class part of the constraint on the cone. The second is its multiplier, whose free part is the news. It depends on $u$ arbitrarily and therefore contains all frequencies. Only its integral over $u$, the memory, is the zero-frequency part of the radiation. The third is the value of $q$ on a single cut, which is the coordinate along the uniform shift, i.e., the Goldstone mode.

\section{The scalar field and its dual form}
\label{sec:scalar_field_dual}
The distinction between asymptotic symmetries and the memory effect is most clearly visible for the scalar field, which carries a memory and a corner charge but no gauge symmetry. It has been proposed that the corresponding symmetry is that of the dual two-form, whose large gauge charge is the scalar soft charge. In the following, we examine this proposal with the canonical description developed above.

\subsection{The two-form on the cone}
\label{sec:tf-cone}
In four dimensions a free massless scalar field is (Hodge) dual to a two-form $B_{ab}$ with field strength $H_{abc}=\partial_aB_{bc}+\partial_bB_{ca}+\partial_cB_{ab}$, Lagrangian $-\tfrac1{12}\sqrt{-g}\,H_{abc}H^{abc}$ and gauge symmetry $\delta_\Lambda B_{ab}=\partial_a\Lambda_b-\partial_b\Lambda_a$ \cite{Kalb-Ramond}.\footnote{Duality here refers to the concept of having two theories where the field strength of one is the Hodge dual of the field strength of the other.} The soft charges of the scalar field \cite{CampigliaCoitoMizera2018} have been proposed to be the charges of large gauge transformations of $B_{ab}$ \cite{CampigliaFreidelHopfmullerSoni2019,FranciaHeissenberg2018} (see also \cite{GonzalezLabrinMiskovic2025}). On the null cone studied in Sec. \ref{sec:leaf} this proposal becomes a precise question: Is the transformation that shifts $\phi_1$ a gauge transformation of the two-form?

To find an answer, we utilize the Dirac analysis of the two-form on $\Nu$, proceeding as in Sec.~\ref{sec:leaf} where computational details are given in Appendix~\ref{app:twoform}. One finds that velocity $\pdu B_{z\zb}$ enters the Lagrangian linearly, multiplied by a component of $H$ that contains no velocity, resulting in the light-front constraint
\begin{align}
\label{eq:PhiB}
\Phi_B&\equiv\pi^{z\zb}+\frac{1}{r^2\gzz}\,H_{rz\zb}\approx0\,,\notag\\
H_{rz\zb}&=\pdr B_{z\zb}-\partial_zB_{r\zb}+\partial_{\zb}B_{rz}\,.
\end{align}
Its bracket with itself is, with $\zeta\equiv\eta/r$,
\begin{align}
\label{eq:brB}
\{\Phi_B[\eta],\Phi_B[\eta']\}=\int\dd r\,\dd^2z\,\gzzi\big(\zeta\,\pdr\zeta'-\zeta'\,\pdr\zeta\big)\,.
\end{align}
The latter follows precisely the structure of Eq.~\eqref{eq:bracket} up to the sign, and the kernel is $\eta\propto r$, as for linearized gravity. All other constraints are first class, namely the three primary constraints $\pi^{ua}\approx0$ and three Gauss constraints, which obey one identity that reflects the invariance of $\delta_\Lambda B$ under $\Lambda_a\to\Lambda_a+\partial_a\sigma$. The count of Table~\ref{tab:cone} then yields $12-2\cdot5-1=1$ function per point, just as for the scalar field.

It is convenient to normalize the radiative component as a function on the sphere, $\hat\beta\equiv-B_{z\zb}/(r\gzz)$ with $\hat\beta\,|_{r\to\infty}=\beta$, and the kernel-smeared constraint as $G_B[\epsilon]\equiv\Phi_B[-r\gzz\,\epsilon]$. Then $G_B[\epsilon]$ generates the uniform shift $\delta\hat\beta=\epsilon$. The consistency condition of $\Phi_B$ is a first-order radial equation for its multiplier, which on shell is $\pdu B_{z\zb}$. It is fixed up to the kernel, and on the falloff class stated below
\begin{align}
\label{eq:NcB}
\pdu\beta\os \nu\,,
\end{align}
with $\nu(u,z,\zb)$ the free part of the multiplier. The boundary terms correspondingly follow as
\begin{align}
\label{eq:dGB}
\delta G_B[\epsilon]&=(\text{bulk})+\oint\dd^2z\,\gzz\,\big[\epsilon\,\delta\hat\beta\big]_{\rin}^{\infty}\,,\notag\\
\delta H_T&\os(\text{bulk})+\oint\dd^2z\,\gzz\,\pdu\beta\,\delta\beta-(\text{term at }\rin)\,.
\end{align}
Eqs. \eqref{eq:dGB} are the two-form analog of Eqs.~\eqref{eq:dG} and \eqref{eq:dH} with the pairing $\mathfrak p_B(\epsilon,\beta)\equiv-\gzz\,\epsilon\,\beta$. The two-form is therefore a fourth instance of the structure of Sec.~\ref{sec:leaf}: the free part of the multiplier is the news, the boundary term of $H_T$ is the news paired with the variation of the radiative datum, and the corner charge $\Qsoft^B[\epsilon]\equiv-\oint\dd^2z\,\gzz\,\epsilon\,\beta$ changes between two cuts by the smeared memory $\Delta\beta$.

The gauge symmetry enters through the falloff class. We take
\begin{align}
\label{eq:classB}
B_{z\zb}&=-r\gzz\,\beta+O(1)\,,\notag\\
B_{rA}&=B^{(0)}_{rA}(z,\zb)+O(r^{-1})\,,
\end{align}
together with $B_{uA}=O(1)$ and $B_{ur}=O(r^{-1})$. The leading coefficient of $B_{rA}$ does not depend on $u$, which keeps $H_{urA}=O(r^{-1})$. The leading part of the field strength, $\calH\equiv\lim_{r\to\infty}H_{rz\zb}$, is gauge invariant, and
\begin{align}
\label{eq:kdef}
\beta=-\gzzi\,\calH+k\,,\qquad k\equiv\gzzi\big(\partial_{\zb}B^{(0)}_{rz}-\partial_zB^{(0)}_{r\zb}\big)\,.
\end{align}
The datum $k(z,\zb)$ is defined on the cut, does not depend on $u$, and is a curl on the sphere, so that $\oint\dd^2z\,\gzz\,k=0$. The gauge transformations that preserve the class have $\Lambda_A=r\,\Lambda^{(-1)}_A(z,\zb)+\dots$ and act as
\begin{align}
\label{eq:gaugeB}
\delta_\Lambda k&=k_\Lambda\equiv\gzzi\big(\partial_{\zb}\Lambda^{(-1)}_z-\partial_z\Lambda^{(-1)}_{\zb}\big)\,,\notag\\
\delta_\Lambda\calH&=0\,,\qquad\delta_\Lambda\beta=k_\Lambda\,.
\end{align}
On the radiative datum $\beta$ they are thus a uniform shift (as the transformations \eqref{eq:sym} are for the Maxwell field and for gravity) and leave the news and the memory unchanged. If the class \eqref{eq:classB} is restricted further by $B^{(0)}_{rA}=0$, the datum $k$ vanishes. The transformations that preserve this stricter class then have $k_\Lambda=0$, so that no large gauge transformation remains.

\subsection{Duality and the symplectic form}
\label{sec:tf-dual}
The duality map is $H_{abc}=\sqrt{-g}\,\tilde\epsilon_{abcd}\,g^{de}\partial_e\phi$ with $\tilde\epsilon_{urz\zb}=1$, that is,
\begin{align}
\label{eq:dualmap}
H_{urz}&=\partial_z\phi\,,\qquad H_{ur\zb}=-\partial_{\zb}\phi\,,\notag\\
H_{rz\zb}&=r^2\gzz\,\pdr\phi\,,\quad H_{uz\zb}=r^2\gzz\,(\pdr\phi-\pdu\phi)\,.
\end{align}
On its image the two Lagrangians agree, the Gauss constraints hold identically, and $\pi^{z\zb}=-\pdr\phi$. The field equation of the two-form becomes an identity in $\phi$ while the wave equation becomes the Bianchi identity of $H$. The multiplier equations of the two theories are therefore different equations. 

It should be emphasized that the fact that the free part of the multiplier is the news in both, Eqs.~\eqref{eq:Nc} and \eqref{eq:NcB}, is not a tautology. At the cut the map gives $\calH=-\gzz\,\phi_1$, hence
\begin{align}
\label{eq:dict}
\beta=\phi_1+k\,,\qquad \pdu\beta=N_\phi\,,\qquad\Delta\beta=\Delta\phi_1\,.
\end{align}
The radiative datum of the two-form is the radiative datum of the scalar field plus the datum $k$, which has no counterpart in the scalar theory and vanishes in the strict class.

The map determines $H$ and therefore $B_{ab}$ up to a gauge transformation. Evaluating the symplectic form \eqref{eq:omega} of the two-form on the image, we find (Appendix~\ref{app:twoform})
\begin{align}
\label{eq:KR}
\omega_B=-\,\omega_\phi-\oint\dd^2z\,\gzz\,\big(\delta_1\phi_1\,\delta_2k-\delta_2\phi_1\,\delta_1k\big)\,,
\end{align}
where $\omega_\phi$ is the symplectic form \eqref{eq:omegaN} of the scalar field and the gauge parameters are taken to vanish near the inner end of the generators. On the cone the two-form theory is thus the scalar theory with the opposite symplectic form, together with one function $k$ on the cut that is canonically conjugate to $\phi_1$. The overall sign reflects the exchange of field and momentum under the duality and has no consequence for our consideration since a generator changes its sign together with the form and the transformation it generates remains the same.

\subsection{What the gauge symmetry acts on}
\label{sec:tf-roles}
To analyze the action of the gauge symmetry, we consider Eq.~\eqref{eq:KR} with the rule $\delta F=\omega_B(X,\delta)$ of Sec.~\ref{sec:proper}. The transformations of the data at the cut are collected in Table~\ref{tab:flows}.

\begin{table}[b]
\caption{Action of the transformations of the two-form theory on the data at the cut, with $\beta=\phi_1+k$.}
\label{tab:flows}
\renewcommand{\arraystretch}{1.3}
\begin{ruledtabular}
\begin{tabular}{lccc}
 & $\delta\phi_1$ & $\delta k$ & $\delta\beta$\\\hline
gauge transformation, relaxed class & $0$ & $k_\Lambda$ & $k_\Lambda$\\
gauge transformation, strict class & $0$ & $0$ & $0$\\
kernel shift & $\epsilon$ & $0$ & $\epsilon$\\
evolution between two cuts & $\Delta\phi_1$ & $0$ & $\Delta\phi_1$
\end{tabular}
\end{ruledtabular}
\end{table}

A large gauge transformation has $X_\phi=0$ and $X_k=k_\Lambda$. Only the last term of Eq.~\eqref{eq:KR} contributes, and
\begin{align}
\label{eq:QL}
Q[\Lambda]=\oint\dd^2z\,\gzz\,k_\Lambda\,\phi_1\,.
\end{align}
The same expression results from the boundary term of the gauge generator with the Gauss constraints imposed (Appendix~\ref{app:twoform}). Its value corresponds to the corner charge of the scalar field, $Q[\Lambda]=\Qsoft[k_\Lambda]$ in the notation of Eq.~\eqref{eq:Qsoft}. It is nevertheless a different function on phase space. The transformation it generates leaves $\phi$ unchanged at every point of the cone and acts on $k$ alone. Moreover, $Q[\Lambda]$ is a proper observable of the two-form theory, whereas the corner charge of the scalar field on a single cut is not (Sec.~\ref{sec:proper}). The difference effectively boils down to the datum $k$: the scalar theory contains nothing on the cut that is conjugate to $\phi_1$ and by Eq.~\eqref{eq:KR} its origin can be traced back to the relaxed class alone. Between two cuts, by Eq.~\eqref{eq:dict},
\begin{align}
\label{eq:DQL}
\Delta Q[\Lambda]=\oint\dd^2z\,\gzz\,k_\Lambda\,\Delta\phi_1\,,
\end{align}
which is the memory of the scalar field smeared with $k_\Lambda$, although the charge commutes with $\phi$ everywhere. With the corner charge of the two-form one finds
\begin{align}
\label{eq:conservedB}
Q[\Lambda]+\Qsoft^B[k_\Lambda]=-\oint\dd^2z\,\gzz\,k_\Lambda\,k\,,
\end{align}
which does not depend on $u$. This reproduces the analog of Eq.~\eqref{eq:conserved} for the two-form.

The transformation that shifts $\phi_1$ is the kernel shift, $X_\psi=\epsilon$ and $X_k=0$. By Eq.~\eqref{eq:KR} it is paired with both ends of the generators,
\begin{align}
\label{eq:FB}
\omega_B(X,\delta)=-\oint\dd^2z\,\gzz\,\epsilon\,\big(\delta\beta-\delta\psi\,|_{\rin}\big)\,,
\end{align}
exactly as in Eq.~\eqref{eq:Fc}, up to the overall sign and the datum $k$ contained in $\beta$. It changes the gauge-invariant field strength, $\delta\calH=-\gzz\,\epsilon$, and is therefore not a gauge transformation. Under the evolution in $u$ the radiative datum moves along this direction at the rate given by the free part of the multiplier, in both canonical formulations.

In conclusion, the gauge transformation of the two-form is also a uniform shift of the radiative datum $\beta$, but it changes the part $k$ of $\beta$ and leaves $\phi$, the news and the memory unchanged. The charge of the large gauge transformation has the value of a scalar corner charge, and its change between two cuts is the smeared memory, Eqs.~\eqref{eq:QL} and \eqref{eq:DQL}. It commutes with the scalar field, in agreement with \cite{CampigliaFreidelHopfmullerSoni2019}, where the charges are found to commute with $\phi$ and are interpreted as edge modes in the centre of the algebra. In Eq.~\eqref{eq:KR} the edge mode is $k$, and the charge is central with respect to the scalar field while it acts on $k$. Since $\oint\dd^2z\,\gzz\,k_\Lambda=0$, the corner charge with constant smearing is not among the charges $Q[\Lambda]$, as also noted in \cite{CampigliaFreidelHopfmullerSoni2019}.

If we choose $B^{(0)}_{rA}=0$ there is no datum $k$, no large gauge transformation, and $Q[\Lambda]=0$, while the news, the memory $\Delta\beta=\Delta\phi_1$ and the corner charge $\Qsoft^B[\epsilon]$ are the same as before (cf. \cite{FranciaHeissenberg2018}).

The dual formulation thus supplies a symmetry whose charge takes the value of the scalar corner charge, but this symmetry acts on a boundary datum that the scalar theory does not possess, and it can be removed by the choice of falloff class without any change of the radiation. The memory of the scalar field and its relation to the free part of the multiplier are the same with and without it.

\section{Discussion}
\label{sec:discussion}
The results of this work can best be summarized with a view to the memory itself. On the part of an outgoing null cone that lies outside the sources, the constraint algorithm leaves one function of retarded time and of the angles undetermined: the news, Eqs.~\eqref{eq:Nc} and \eqref{eq:Nc12}. The memory is its integral over retarded time, i.e., over multiple consecutive cuts of $\scrip$, Eq.~\eqref{eq:balance}. It is therefore not an additional structure of the theory, but the accumulated value of the one quantity that the data on a single cone do not fix. The same function simultaneously controls the two places in which the memory appears in the canonical descriptions. On the cone, it multiplies the boundary term that prevents the total Hamiltonian from being differentiable, Eq.~\eqref{eq:dH}, so that the memory is the change of the corner charge between two cuts. At $\scrip$, the integral of this boundary term is the symplectic potential of the radiative phase space, Eq.~\eqref{eq:bridge}. With respect to the resulting symplectic form the memory generates the uniform shift of the radiative datum, Eq.~\eqref{eq:Mgen}.

None of these statements requires a reference to an (asymptotic) symmetry. In fact, they are derived from the equations of motions on the null cone alone, a property that will be utilized in a companion work. They hold equally for the scalar field, for instance, which has no gauge symmetry at all. Where an asymptotic symmetry exists, its relation to the memory is that of two conjugate quantities: the symmetry shifts the radiative datum by a function on the sphere that is independent of $u$, while the memory is the difference of this datum between two cuts. The memory is therefore invariant under the symmetry. We highlight that this conclusion does not rest on the restriction to symmetry parameters that are $u$-independent. A symmetry parameter that depends on $u$ at leading order however does not preserve the falloff classes considered here. In a wider class that admits such there are generally two possibilities: If the transformation is a gauge transformation of the full field it leaves the gauge-invariant quantity whose retarded-time integral is the observable effect, i.e., the leading field strength or the linearized curvature, unchanged. If instead it does change the latter, it is not a symmetry but a change of the news. The change of the radiative datum between two cuts and its uniform shift are thus two distinct zero modes, as noted for Maxwell theory in \cite{Pasterski2017}. The former arises from the news alone.

The close association of the memory with the symmetry has two main sources. Firstly, the configurations before and after a burst of radiation are both free of news and differ by a function on the sphere only. For the electric part, this difference has the form of the transformation in Eq.~\eqref{eq:sym}, so that the memory can be described as a transition between two configurations related by an asymptotic symmetry \cite{StromingerZhiboedov2016}. This describes the result of the process and not its cause. The two configurations are separated by the radiation and not by a transformation acting on one solution. For the magnetic part of the memory no such description exists. Secondly, the equation that determines the electric part of the memory, Eq.~\eqref{eq:imprint}, was obtained in this context as the conservation law of the symmetry charge \cite{Strominger2014BMS,HeLysovMitraStrominger2015}. As a result, the memory appears as a consequence of the symmetry, although the same equation follows from the constraint alone which ultimately arises from choosing a null foliation and the fields being massless. The dual formulation of the scalar field makes the distinction explicit, since there a gauge symmetry with a charge of the same value can be added or removed by the choice of falloff class without any change of the radiation, Eq.~\eqref{eq:KR}. The matching of the data between past and future null infinity on which the scattering formulation of the symmetry is based \cite{HMPS2014,Pasterski2017} is not addressed here since our analysis involves $\scrip$ alone.

We highlight that our conclusion does not affect the use of flux-balance laws to compute the memory. The supermomentum balance law corresponds, in the present description, to the second relation of Eq.~\eqref{eq:transfer} integrated between two cuts, Eq.~\eqref{eq:imprint}. It is thus the leading part of a constraint, i.e., a component of the field equations at $\scrip$ being valid on every solution, independently of whether the Coulombic datum $\mdat$ is interpreted as the density of a symmetry charge. The symmetry provides the name of the conserved combination in Eq.~\eqref{eq:conserved} and organizes the balance laws for all smearing functions. Yet, the content of the law is the field equation. Solving it for the radiative datum gives the electric part of the memory in terms of the change of the mass aspect. We note that the balance laws determine the memory only once the change of the Coulombic datum is known. Further, they do not determine the news, which on the exterior cone remains the free function, fixed by the sources or by the data on the world tube. The laws are thus a relation between two consequences of the same history of the multiplier, Eqs.~\eqref{eq:balance} and \eqref{eq:imprint}. In practice, they yield the electric part only, since the divergences in Eq.~\eqref{eq:imprint} annihilate the magnetic part.

Our derivation is restricted to the linearized theory, in which the flux of the supertranslation charge is linear in the news. In general relativity the mass-loss formula contains in addition the energy flux, which is quadratic in the news and is the source of the non-linear memory \cite{Christodoulou1991,BondiVanDerBurgMetzner1962,Sachs1962}. The argument given above carries over since the full balance laws are again a component of the Einstein equations at $\scrip$. The same holds for the comparison with the supermomentum of \cite{WaldZoupas2000} on cuts with non-vanishing news, and for the bracket algebra of the proper observables on a finite part of $\scrip$. We leave the precise computations and the comparison of the two canonical approaches in full GR to future work.

\section*{Acknowledgements}
We thank Jann Zosso for fruitful discussions on the matter of memory in general. We also thank Fabio D'Ambrosio for early discussions on the role of null hypersurfaces and corner terms. FG and DM are supported by the Deutsche Forschungsgemeinschaft (DFG, German Research Foundation) under Germany’s Excellence Strategy EXC 2181/1 - 390900948 (the Heidelberg STRUCTURES Excellence Cluster). DM is further supported by the Special Research Fund (Bijzonder Onderzoeksfonds, BOF) of KU Leuven under grant number C16/26/007.

\appendix
\section{Radial integration on the cone}
\label{app:radial}
This appendix collects the falloff classes and the equations that hold along the generators of the null cone relevant to Secs.~\ref{sec:inner} and \ref{sec:spin12}.

\subsection{Maxwell theory}
In accordance with literature, we define the class $A_u=O(r^{-1})$, $A_r=O(r^{-2})$ and $A_A=A^{(0)}_A+O(r^{-1})$, so that $F_{rA}=O(r^{-2})$, $F_{ur}=\Cdat/r^2+O(r^{-3})$ and $F_{AB}=O(1)$. The momenta are $\pi^u=0$, $\pi^r=r^2\gzz F_{ur}$, $\pi^z=F_{r\zb}$ and its conjugate. The Gauss constraint, with the light-front constraints inserted, and the Bianchi identity are equations along the generators of $\Nu$,
\begin{align}
\label{eq:app-MaxwellCoulomb}
\pdr\big(r^2F_{ur}\big)&=-D^AF_{rA}\,,\notag\\
\pdr F_{AB}&=D_AF_{rB}-D_BF_{rA}\,,
\end{align}
which determine $F_{ur}$ and $F_{AB}$ from the datum $F_{rA}$ and from their values at $r=\rin$. Integrating Eq. \eqref{eq:multM} from $\rin$ to infinity yields the Maxwell counterpart of Eq. \eqref{eq:Nc},
\begin{align}
\nu_A={}&\nu^{\rm in}_A-\half\,F_{rA}\big|_{\rin}\notag\\
&+\half\int_{\rin}^\infty\!\dd r\,\Big(\partial_AF_{ur}+\frac{1}{r^2}\,D^BF_{BA}\Big)\,,
\end{align}
with $\nu^{\rm in}_A\equiv F_{uA}|_{\rin}$. At a regular vertex the components of a smooth field strength in the angular basis behave as $F_{uA},F_{rA}=O(r)$ and $F_{AB},\,r^2F_{ur}=O(r^2)$, so that all inner values vanish and \eqref{eq:vertexM} follows. In the gauge $A_r=0$, with $a_A(r)\equiv\int_0^r\dd r'\,F_{rA}$, it reads
\begin{align}
N_A\os\half\int_0^\infty\!\frac{\dd r}{r^2}\,\Big(&D^BD_Ba_A-D^BD_Aa_B\notag\\
&-D_AD^Ba_B\Big)\,.
\end{align}

\subsection{Linearized gravity}
For linearized Einstein gravity, expressed through the massless Fierz--Pauli action \cite{FierzPauli1939}, the Lagrangian is
\begin{align}
\label{eq:app-FP}
\mathcal L_{\rm FP}=\sqrt{-g}\,\Big[&-\tfrac14\,\nabla_ch_{ab}\nabla^ch^{ab}+\tfrac14\,\nabla_ch\,\nabla^ch\notag\\
&-\tfrac12\,\nabla_ch\,V^c+\tfrac12\,V_cV^c\Big]\,,
\end{align}
with $V^a\equiv\nabla_bh^{ba}$ and $h\equiv g^{ab}h_{ab}$, where $g_{ab}$ is the flat metric, Eq. \eqref{eq:metric}, and $\nabla_a$ its covariant derivative. It is invariant up to a total derivative under $\delta_\xi h_{ab}=\nabla_a\xi_b+\nabla_b\xi_a$. We apply the falloff
\begin{align}
\label{eq:app-class}
h_{rr}&=h_{rA}=0\,,\qquad h_{uu}=\frac{h^{(1)}_{uu}}{r}+\dots\,,\notag\\
h_{ur}&=\frac{h^{(2)}_{ur}}{r^2}+\dots\,,\qquad h_{uA}=h^{(0)}_{uA}+\dots\,,\notag\\
h_{AB}&=r\,C_{AB}+h^{(0)}_{AB}+\dots\,,\notag\\
\mdat&\equiv h^{(1)}_{uu}+\pdu T^{(0)}\,,\qquad T\equiv\half\,\gamma^{AB}h_{AB}=T^{(0)}+\dots\,,
\end{align}
with trace-free $C_{AB}$. In Bondi gauge $T=0$ and $h^{(1)}_{uu}=2M_B$, with $M_B$ the Bondi mass aspect. The $rr$ and $rA$ components of the linearized Einstein equations contain no derivative with respect to $u$ in this gauge,
\begin{align}
2\,\pdr h_{ur}&=-\pdr^2\Big(\frac Tr\Big)\,,\notag\\
\pdr\Big[r^4\pdr\Big(\frac{h_{uA}}{r^2}\Big)\Big]&=r^2\pdr\Big[\frac{D^Bh_{AB}-2D_AT}{r^2}\Big]\notag\\
&\quad+r^4\pdr\Big(\frac{D_Ah_{ur}}{r^2}\Big)\,,
\end{align}
and determine $h_{ur}$ and $h_{uA}$ along the generators in terms of $h_{AB}$ and of integration functions at $r=\rin$. At leading order the second equation yields $h^{(0)}_{uA}=\half D^BC_{AB}$. The $zz$ component recovers Eq.\eqref{eq:multG}. Integrated from $\rin$ to infinity one finds
\begin{align}
\nu_{zz}={}&\nu^{\rm in}_{zz}-\half\,\pdr\chi_{zz}\big|_{\rin}\notag\\
&-\int_{\rin}^\infty\!\frac{\dd r}{r}\,\Big(D_zD_zh_{ur}-\pdr D_zh_{uz}\Big)\,,
\end{align}
with $\nu^{\rm in}_{zz}\equiv\pdu\chi_{zz}|_{\rin}$, the counterpart of Eq. \eqref{eq:Nc}. The $uu$ component at order $r^{-2}$ is the second equation of \eqref{eq:transfer}.

The counting of Table~\ref{tab:cone} rests on the following observation. The four primary constraints conjugate to $h_{ua}$ are first class, and their consistency conditions are four secondary constraints $\mathcal C^{(a)}$. Those with an angular index do not commute with the light-front constraints. The generator of the linearized diffeomorphism $\delta_\xi h_{ab}=\nabla_a\xi_b+\nabla_b\xi_a$ contains them, however, only in the combination $\mathcal C^{(z)}[\xi_z]-\Phi^{zz}[2D_z\xi_z]$ and its conjugate, since $\delta_\xi h_{zz}=2D_z\xi_z$. These combinations commute with all constraints. The second-class set therefore consists of $\Phi^{zz}$ and $\Phi^{\zb\zb}$ alone, and the kernel of their bracket \eqref{eq:br12} is exactly $\eta=r\,\epsilon_{zz}(z,\zb)$.

\subsection{The supertranslation charge}
\label{app:charge}
The linearized diffeomorphisms that preserve the class \eqref{eq:app-class} are, at leading order, $\xi_u=-(f+\half D^2f)$, $\xi_r=-f$ and $\xi_A=-r\,\partial_Af$ with $f=f(z,\zb)$. They act on the shear as in Eq.~\eqref{eq:sym} and leave $N_{AB}$ and $\mdat$ unchanged. To obtain a transformation that is tangent to the phase space also on an exterior cone, we multiply $\xi$ by a radial profile $\chi(r)$ that vanishes in a neighbourhood of $\rin$ and tends to one at the cut. The charge is defined by the rule that also fixes the corner charge, $\delta Q[\xi]=\omega(\delta_\xi,\delta)$, which for a linear theory gives
\begin{equation}
Q[\xi]=\int\dd r\,\dd^2z\sum_I\big(\delta_\xi h_I\,\pi^I[h]-h_I\,\pi^I[\delta_\xi h]\big)\,.
\end{equation}
Note that the integrand contains $\chi$ up to its second derivative in $r$. Integrated over the sphere it can be rewritten as a total radial derivative, $\pdr\oint\dd^2z\,(\chi\,k_0+\chi'k_1)$, and the coefficients of $r^3$, $r^2$ and $r$ in $\oint\dd^2z\,k_0$ vanish. The charge is therefore finite and equal to the term of order $r^0$,
\begin{equation}
Q[\xi_f]\os2\oint\dd^2z\,\gzz\,f\,\mdat\,.
\end{equation}
The radiative pairing of Eq. \eqref{eq:pair} does not appear in it. The same rule applied to Maxwell theory, with the gauge parameter $\chi(r)\lambda$, gives $Q[\lambda]=\oint\dd^2z\,\gzz\,\lambda\,\Cdat$.

\textcolor{red}{The} action of the supertranslation on the corner charge follows without the use of any field equation. The shift generated by $G[\epsilon]$ changes only the pairs $(h_{zz},\pi^{zz})$ and $(h_{\zb\zb},\pi^{\zb\zb})$, on which $\delta_\xi h_{zz}=r\,\chi\,\delta_fC_{zz}$. In the integrand of $\omega(\delta_\xi,\delta_\epsilon)$ the terms without $\chi'$ cancel between the two pairs, and what remains is $-\chi'(r)\,\mathfrak p(\epsilon,\delta_fC)$. Hence
\begin{equation}
\delta_\epsilon Q[\xi_f]=-\delta_f\Qsoft[\epsilon]=\oint\dd^2z\,\gzz\,f\,D^AD^B\epsilon_{AB}\,,
\end{equation}
which depends on the profile only through $\chi(\infty)-\chi(\rin)=1$. With $\epsilon_{AB}=\Delta C_{AB}$ the right-hand side is the change of $Q[\xi_f]$ between two cuts that follows from Eq.~\eqref{eq:transfer}.

\section{Symplectic flux through null infinity}
\label{app:flux}
This appendix contains the derivation of Eqs.~\eqref{eq:domega} and \eqref{eq:bridge}.

\subsection{Non-conservation of the symplectic form}
Let $H$ be a Hamiltonian for canonical pairs $(\varphi_I,\pi^I)$ whose variation has the form
\begin{align}
\delta H=\int\dd r\,\dd^2z\,\big(E^I\,\delta\varphi_I+E_I\,\delta\pi^I\big)+B[\delta]\,,
\end{align}
with a boundary term $B[\delta]$, and let the equations of motion be $\pdu\varphi_I=E_I$, $\pdu\pi^I=-E^I$. For two solutions $\delta_{1,2}$ of the linearized equations $\pdu\delta\varphi_I=\delta E_I$, $\pdu\delta \pi^I=-\delta E^I$, the form \eqref{eq:omega} obeys
\begin{align}
\frac{\dd\omega}{\dd u}=\int\dd r\,\dd^2z\,\big(\delta_1E_I\,\delta_2\pi^I-\delta_1\varphi_I\,\delta_2E^I\big)-(1\leftrightarrow2)\,.
\end{align}
The identity $\delta_1(\delta_2H)=\delta_2(\delta_1H)$ for commuting variations reads
\begin{align}
\int\dd r\,\dd^2z\,\big(\delta_1E^I\,\delta_2\varphi_I+\delta_1E_I\,\delta_2\pi^I\big)-(1\leftrightarrow2)\notag\\
=-\big(\delta_1B[\delta_2]-\delta_2B[\delta_1]\big)\,.
\end{align}
Hence
\begin{align}
\label{eq:app-thm}
\frac{\dd}{\dd u}\,\omega(\delta_1,\delta_2)=-\big(\delta_1B[\delta_2]-\delta_2B[\delta_1]\big)\,.
\end{align}
For the total Hamiltonian the terms $\int\delta\lambda\,\Phi$ vanish on the constraint surface to which the variations above are taken to be tangent to. With $B[\delta]=-\oint\dd^2z\,\mathfrak p(N,\delta q)$ from Eq.~\eqref{eq:dH}, we recover Eq.~\eqref{eq:domega}.

\subsection{Direct verification}
The same result follows from the conserved symplectic current $J^\mu(\delta_1,\delta_2)$ of each theory, $\partial_\mu J^\mu=0$ on solutions of the linearized equations, whose component $J^u$ is the integrand of Eq.~\eqref{eq:omega}. Then $\dd\omega/\dd u=-\oint\dd^2z\,[J^r]_{\rin}^{\infty}$, and $\mathcal F_{\rm in}\equiv-\int_{u_1}^{u_2}\dd u\oint\dd^2z\,J^r|_{\rin}$ in Eq.~\eqref{eq:bridge}.

For the scalar field, with $\psi=r\phi$,
\begin{align}
J^r=-\gzz\big[&\pdu\delta_1\psi\,\delta_2\psi+\delta_1\psi\,\pdr\delta_2\psi\big]-(1\leftrightarrow2)\,,
\end{align}
which tends to $\gzz(\delta_1\phi_1\,\delta_2N_\phi-\delta_2\phi_1\,\delta_1N_\phi)$ at the cut. For Maxwell theory, $J^\mu=-r^2\gzz\,(\delta_1A_\nu\,\delta_2F^{\mu\nu}-\delta_2A_\nu\,\delta_1F^{\mu\nu})$ and
\begin{align}
\label{eq:app-JM}
J^r={}&\delta_1A_z\big(\delta_2F_{u\zb}-\delta_2F_{r\zb}\big)+\delta_1A_{\zb}\big(\delta_2F_{uz}-\delta_2F_{rz}\big)\notag\\
&-r^2\gzz\,\delta_1A_u\,\delta_2F_{ur}-(1\leftrightarrow2)\,.
\end{align}
On the class of Appendix~\ref{app:radial} the terms with $F_{rA}$ and $A_u$ vanish for $r\to\infty$ and $F_{uA}\to N_A$, which gives the integrand of Eq.~\eqref{eq:Oscri}. Without the condition $A_u=O(r^{-1})$ the term $-\gzz\,\delta_1A^{(0)}_u\,\delta_2\Cdat$ remains and $N_A$ is replaced by $F^{(0)}_{uA}$.

For linearized gravity, $J^\mu=\sum_I\delta_1h_I\,\delta_2(\partial\mathcal L/\partial(\partial_\mu h_I))-(1\leftrightarrow2)$ for the Fierz--Pauli Lagrangian, the sum running over the ten components. We have expanded $J^r$ on the class \eqref{eq:app-class}, with subleading coefficients kept arbitrary, by computer algebra. With the leading parts of the $rr$, $rA$ and $uu$ equations imposed, that is, $h_{ur}=O(r^{-2})$, $h_{uu}=O(r^{-1})$ and $h^{(0)}_{uA}=\half D^BC_{AB}$, the terms of order $r^4$ to $r$ are total derivatives on the sphere, and
\begin{align}
\label{eq:app-JG}
\lim_{r\to\infty}\oint\dd^2z\,J^r={}&\oint\dd^2z\,\frac{\gzzi}{2}\big[\delta_1C_{zz}\,\delta_2N_{\zb\zb}\notag\\
&+\delta_1C_{\zb\zb}\,\delta_2N_{zz}\big]-(1\leftrightarrow2)\,,
\end{align}
which is the integrand of Eq.~\eqref{eq:Oscri} for gravity. Neither the mass aspect nor the subleading coefficients contribute.

\section{The two-form on the cone}
\label{app:twoform}
This appendix contains the Dirac analysis of the two-form on $\Nu$ and the derivation of Eq.~\eqref{eq:KR}.

\subsection{Constraints and multiplier}
The independent components of $H$ are $H_{urA}=\pdu B_{rA}-\pdr B_{uA}+\partial_AB_{ur}$, $H_{uz\zb}=\pdu B_{z\zb}+\mathfrak b$ with $\mathfrak b\equiv\partial_{\zb}B_{uz}-\partial_zB_{u\zb}$, and $H_{rz\zb}$ of Eq.~\eqref{eq:PhiB}. In the coordinates \eqref{eq:metric},
\begin{align}
\mathcal L_B=H_{urz}H_{ur\zb}-\frac{1}{r^2\gzz}\,H_{uz\zb}H_{rz\zb}+\frac{1}{2r^2\gzz}\,H_{rz\zb}^2\,.
\end{align}
The canonical variables are the six components $B_{ur},B_{uA},B_{rA},B_{z\zb}$ and their momenta,
\begin{align}
\pi^{rz}&=H_{ur\zb}\,,\qquad\pi^{r\zb}=H_{urz}\,,\qquad\pi^{ua}=0\,,\notag\\
\pi^{z\zb}&=-\frac{1}{r^2\gzz}\,H_{rz\zb}\,.
\end{align}
The first two relations can be solved for the velocities of $B_{rA}$. The others are the primary constraints $\pi^{ua}\approx0$ and $\Phi_B\approx0$, and the canonical Hamiltonian density is
\begin{align}
\mathcal H_c={}&\pi^{rz}\pi^{r\zb}-\pi^{rz}\big(\partial_zB_{ur}-\pdr B_{uz}\big)\notag\\
&-\pi^{r\zb}\big(\partial_{\zb}B_{ur}-\pdr B_{u\zb}\big)\notag\\
&+\frac{1}{r^2\gzz}\Big(\mathfrak b\,H_{rz\zb}-\half\,H_{rz\zb}^2\Big)\,.
\end{align}
Eq.~\eqref{eq:brB} follows from $\delta\Phi_B[\eta]/\delta\pi^{z\zb}=\eta$ and $\delta\Phi_B[\eta]/\delta B_{z\zb}=-\pdr\big(\eta/(r^2\gzz)\big)$. The consistency conditions of $\pi^{ua}\approx0$ are the Gauss constraints
\begin{align}
\label{eq:app-Gauss}
\mathcal G^r&=-\partial_z\pi^{rz}-\partial_{\zb}\pi^{r\zb}\,,\qquad
\mathcal G^z=\pdr\pi^{rz}-\partial_{\zb}\pi^{z\zb}\,,\notag\\
\mathcal G^{\zb}&=\pdr\pi^{r\zb}+\partial_z\pi^{z\zb}\,,
\end{align}
with $\pdr\mathcal G^r+\partial_z\mathcal G^z+\partial_{\zb}\mathcal G^{\zb}=0$ identically. They contain momenta only and commute with all constraints, since $\Phi_B$ depends on $B_{ab}$ through $H_{rz\zb}$. There are no further constraints. With three first-class primary constraints, two independent first-class secondary constraints and the second-class constraint $\Phi_B$, the count is $12-2\cdot5-1=1$.

The consistency condition of $\Phi_B$ reads, with multiplier $\mu_{z\zb}\os\pdu B_{z\zb}$,
\begin{align}
\pdr\Big(\frac{\mu_{z\zb}}{r}\Big)&=-\frac{r\gzz}{2}\,\mathcal S\,,\notag\\
\mathcal S&\equiv\pdr\Big[\frac{\mathfrak b-H_{rz\zb}}{r^2\gzz}\Big]+\frac{\pdr\mathfrak b-\partial_z\pi^{rz}+\partial_{\zb}\pi^{r\zb}}{r^2\gzz}\,,
\end{align}
and is the field equation of $B_{z\zb}$. On the class \eqref{eq:classB} one has $\mathcal S=O(r^{-3})$, so that
\begin{align}
\mu_{z\zb}=-r\gzz\,\nu+\frac{r\gzz}{2}\int_r^\infty\!\dd r'\,r'\,\mathcal S\,,
\end{align}
with the integral of order $r^{-1}$, which gives Eq.~\eqref{eq:NcB}. As for the scalar field, the kernel element is not regular at a vertex, and a free function $\nu$ requires an exterior cone.

On the class \eqref{eq:classB} the Gauss constraints fix the leading momenta, $\pi^{rz}=r^{-1}\partial_{\zb}(\gzzi\calH)+\dots$ and $\pi^{r\zb}=-r^{-1}\partial_z(\gzzi\calH)+\dots$. In contrast to Maxwell theory, the cut carries no Coulombic datum that is independent of the radiative one. The gauge generator is $G[\Lambda]=\int\dd r\,\dd^2z\,(\pdu\Lambda_b\,\pi^{ub}-\Lambda_b\,\mathcal G^b)$, and its boundary term at the cut is the variation of
\begin{align}
Q[\Lambda]&=\lim_{r\to\infty}\oint\dd^2z\,\big(\Lambda_z\pi^{rz}+\Lambda_{\zb}\pi^{r\zb}\big)\notag\\
&\approx-\oint\dd^2z\,k_\Lambda\,\calH\,,
\end{align}
after one integration by parts on the sphere. With $\calH=-\gzz\phi_1$ this is Eq.~\eqref{eq:QL}.

\subsection{The symplectic form on the image of the duality map}
The map \eqref{eq:dualmap} fixes $B_{ab}$ up to a gauge transformation, and we proceed in two steps. First we choose the representative $\hat B_{rA}=0$, $\hat B_{z\zb}=\hat F$ with $\pdr\hat F=r^2\gzz\,\pdr\phi$ and $\hat F\,|_{\rin}=0$. The components $B_{ua}$ do not enter Eq.~\eqref{eq:omega}, since their momenta vanish. The canonical pairs are $(\phi,\pdr\hat F)$ for the scalar field and $(\hat F,-\pdr\phi)$ for the two-form, and the sum of the two integrands of Eq.~\eqref{eq:omega} is the total derivative
\begin{align}
\pdr\big(\delta_1\phi\,\delta_2\hat F-\delta_2\phi\,\delta_1\hat F\big)\,.
\end{align}
For $r\to\infty$ the leading terms $\delta\phi=\delta\phi_1/r$ and $\delta\hat F=-r\gzz\,\delta\phi_1$ cancel in the antisymmetrization and the remainder vanishes, so that $\omega_B[\hat B]=-\omega_\phi$.

Second, a general configuration on the image is $B=\hat B+\dd\Lambda$ with a parameter $\Lambda_a$ that depends on the configuration. For arbitrary momenta,
\begin{align}
\sum_I(\dd\Lambda)_I\,\pi^I={}&\pdr\big(\Lambda_z\pi^{rz}+\Lambda_{\zb}\pi^{r\zb}\big)-\Lambda_b\,\mathcal G^b\notag\\
&+(\text{total derivative on the sphere})\,,
\end{align}
where $I$ runs over $rz$, $r\zb$ and $z\zb$. The momenta are gauge invariant and their variations obey the Gauss constraints. For $\Lambda_a$ that vanishes near $\rin$ this gives
\begin{align}
\omega_B[B]-\omega_B[\hat B]={}&\lim_{r\to\infty}\oint\dd^2z\,\big[\delta_1\Lambda_z\,\delta_2\pi^{rz}\notag\\
&+\delta_1\Lambda_{\zb}\,\delta_2\pi^{r\zb}-(1\leftrightarrow2)\big]\,.
\end{align}
With $\Lambda_A=r\Lambda^{(-1)}_A+\dots$, with the leading momenta $\pi^{rz}=-\partial_{\zb}\phi_1/r$ and $\pi^{r\zb}=\partial_z\phi_1/r$ on the image, and with $k=\gzzi(\partial_{\zb}\Lambda^{(-1)}_z-\partial_z\Lambda^{(-1)}_{\zb})$ for $B=\hat B+\dd\Lambda$, one integration by parts on the sphere yields the last term of Eq.~\eqref{eq:KR}.

Two remarks are in order. The representative $\hat B_{z\zb}$ contains the term $-2\gzz\,\phi_2\ln r$ and is not in the class \eqref{eq:classB}. Within the class the term of order $r^{-1}$ of $H_{rz\zb}$ is carried by the subleading part of $B_{rA}$, which is possible if $\oint\dd^2z\,\gzz\,\phi_2=0$. This quantity is conserved by the wave equation, and it vanishes in the absence of incoming radiation. The gauge transformation that removes the logarithm is subleading and does not contribute to the boundary term above. Finally, if $\Lambda_a$ does not vanish at the inner end, the same boundary term appears there.

\bibliographystyle{apsrev4-2}
\bibliography{bec_mem_refs}

\begin{thebibliography}{49}%
\makeatletter
\providecommand \@ifxundefined [1]{%
 \@ifx{#1\undefined}
}%
\providecommand \@ifnum [1]{%
 \ifnum #1\expandafter \@firstoftwo
 \else \expandafter \@secondoftwo
 \fi
}%
\providecommand \@ifx [1]{%
 \ifx #1\expandafter \@firstoftwo
 \else \expandafter \@secondoftwo
 \fi
}%
\providecommand \natexlab [1]{#1}%
\providecommand \enquote  [1]{``#1''}%
\providecommand \bibnamefont  [1]{#1}%
\providecommand \bibfnamefont [1]{#1}%
\providecommand \citenamefont [1]{#1}%
\providecommand \href@noop [0]{\@secondoftwo}%
\providecommand \href [0]{\begingroup \@sanitize@url \@href}%
\providecommand \@href[1]{\@@startlink{#1}\@@href}%
\providecommand \@@href[1]{\endgroup#1\@@endlink}%
\providecommand \@sanitize@url [0]{\catcode `\\12\catcode `\$12\catcode `\&12\catcode `\#12\catcode `\^12\catcode `\_12\catcode `\%12\relax}%
\providecommand \@@startlink[1]{}%
\providecommand \@@endlink[0]{}%
\providecommand \url  [0]{\begingroup\@sanitize@url \@url }%
\providecommand \@url [1]{\endgroup\@href {#1}{\urlprefix }}%
\providecommand \urlprefix  [0]{URL }%
\providecommand \Eprint [0]{\href }%
\providecommand \doibase [0]{https://doi.org/}%
\providecommand \selectlanguage [0]{\@gobble}%
\providecommand \bibinfo  [0]{\@secondoftwo}%
\providecommand \bibfield  [0]{\@secondoftwo}%
\providecommand \translation [1]{[#1]}%
\providecommand \BibitemOpen [0]{}%
\providecommand \bibitemStop [0]{}%
\providecommand \bibitemNoStop [0]{.\EOS\space}%
\providecommand \EOS [0]{\spacefactor3000\relax}%
\providecommand \BibitemShut  [1]{\csname bibitem#1\endcsname}%
\let\auto@bib@innerbib\@empty
\bibitem [{\citenamefont {Zel'dovich}\ and\ \citenamefont {Polnarev}(1974)}]{ZeldovichPolnarev1974}%
  \BibitemOpen
  \bibfield  {author} {\bibinfo {author} {\bibfnamefont {Y.~B.}\ \bibnamefont {Zel'dovich}}\ and\ \bibinfo {author} {\bibfnamefont {A.~G.}\ \bibnamefont {Polnarev}},\ }\href@noop {} {\bibfield  {journal} {\bibinfo  {journal} {Sov. Astron.}\ }\textbf {\bibinfo {volume} {18}},\ \bibinfo {pages} {17} (\bibinfo {year} {1974})}\BibitemShut {NoStop}%
\bibitem [{\citenamefont {Braginsky}\ and\ \citenamefont {Thorne}(1987)}]{BraginskyThorne1987}%
  \BibitemOpen
  \bibfield  {author} {\bibinfo {author} {\bibfnamefont {V.~B.}\ \bibnamefont {Braginsky}}\ and\ \bibinfo {author} {\bibfnamefont {K.~S.}\ \bibnamefont {Thorne}},\ }\href {https://doi.org/10.1038/327123a0} {\bibfield  {journal} {\bibinfo  {journal} {Nature}\ }\textbf {\bibinfo {volume} {327}},\ \bibinfo {pages} {123} (\bibinfo {year} {1987})}\BibitemShut {NoStop}%
\bibitem [{\citenamefont {Christodoulou}(1991)}]{Christodoulou1991}%
  \BibitemOpen
  \bibfield  {author} {\bibinfo {author} {\bibfnamefont {D.}~\bibnamefont {Christodoulou}},\ }\href {https://doi.org/10.1103/PhysRevLett.67.1486} {\bibfield  {journal} {\bibinfo  {journal} {Phys. Rev. Lett.}\ }\textbf {\bibinfo {volume} {67}},\ \bibinfo {pages} {1486} (\bibinfo {year} {1991})}\BibitemShut {NoStop}%
\bibitem [{\citenamefont {Bieri}\ and\ \citenamefont {Garfinkle}(2013)}]{Bieri_2013}%
  \BibitemOpen
  \bibfield  {author} {\bibinfo {author} {\bibfnamefont {L.}~\bibnamefont {Bieri}}\ and\ \bibinfo {author} {\bibfnamefont {D.}~\bibnamefont {Garfinkle}},\ }\href {https://doi.org/10.1088/0264-9381/30/19/195009} {\bibfield  {journal} {\bibinfo  {journal} {Classical and Quantum Gravity}\ }\textbf {\bibinfo {volume} {30}},\ \bibinfo {pages} {195009} (\bibinfo {year} {2013})}\BibitemShut {NoStop}%
\bibitem [{\citenamefont {Tolish}\ and\ \citenamefont {Wald}(2014)}]{TolishWald2014}%
  \BibitemOpen
  \bibfield  {author} {\bibinfo {author} {\bibfnamefont {A.}~\bibnamefont {Tolish}}\ and\ \bibinfo {author} {\bibfnamefont {R.~M.}\ \bibnamefont {Wald}},\ }\href {https://doi.org/10.1103/PhysRevD.89.064008} {\bibfield  {journal} {\bibinfo  {journal} {Phys. Rev. D}\ }\textbf {\bibinfo {volume} {89}},\ \bibinfo {pages} {064008} (\bibinfo {year} {2014})},\ \Eprint {https://arxiv.org/abs/1401.5831} {arXiv:1401.5831 [gr-qc]} \BibitemShut {NoStop}%
\bibitem [{\citenamefont {Inchausp\'e}\ \emph {et~al.}(2025)\citenamefont {Inchausp\'e}, \citenamefont {Gasparotto}, \citenamefont {Blas}, \citenamefont {Heisenberg}, \citenamefont {Zosso},\ and\ \citenamefont {Tiwari}}]{InchauspeEtAl2025}%
  \BibitemOpen
  \bibfield  {author} {\bibinfo {author} {\bibfnamefont {H.}~\bibnamefont {Inchausp\'e}}, \bibinfo {author} {\bibfnamefont {S.}~\bibnamefont {Gasparotto}}, \bibinfo {author} {\bibfnamefont {D.}~\bibnamefont {Blas}}, \bibinfo {author} {\bibfnamefont {L.}~\bibnamefont {Heisenberg}}, \bibinfo {author} {\bibfnamefont {J.}~\bibnamefont {Zosso}},\ and\ \bibinfo {author} {\bibfnamefont {S.}~\bibnamefont {Tiwari}},\ }\href {https://doi.org/10.1103/PhysRevD.111.044044} {\bibfield  {journal} {\bibinfo  {journal} {Phys. Rev. D}\ }\textbf {\bibinfo {volume} {111}},\ \bibinfo {pages} {044044} (\bibinfo {year} {2025})},\ \Eprint {https://arxiv.org/abs/2406.09228} {arXiv:2406.09228 [gr-qc]} \BibitemShut {NoStop}%
\bibitem [{\citenamefont {Cogez}\ \emph {et~al.}(2026)\citenamefont {Cogez}, \citenamefont {Gasparotto}, \citenamefont {Zosso}, \citenamefont {Inchausp\'e}, \citenamefont {Pitte}, \citenamefont {Maga\~na Zertuche}, \citenamefont {Petiteau},\ and\ \citenamefont {Besancon}}]{CogezEtAl2026}%
  \BibitemOpen
  \bibfield  {author} {\bibinfo {author} {\bibfnamefont {A.}~\bibnamefont {Cogez}}, \bibinfo {author} {\bibfnamefont {S.}~\bibnamefont {Gasparotto}}, \bibinfo {author} {\bibfnamefont {J.}~\bibnamefont {Zosso}}, \bibinfo {author} {\bibfnamefont {H.}~\bibnamefont {Inchausp\'e}}, \bibinfo {author} {\bibfnamefont {C.}~\bibnamefont {Pitte}}, \bibinfo {author} {\bibfnamefont {L.}~\bibnamefont {Maga\~na Zertuche}}, \bibinfo {author} {\bibfnamefont {A.}~\bibnamefont {Petiteau}},\ and\ \bibinfo {author} {\bibfnamefont {M.}~\bibnamefont {Besancon}},\ }\href {https://doi.org/10.1103/b9ld-dqq4} {\bibfield  {journal} {\bibinfo  {journal} {Phys. Rev. D}\ }\textbf {\bibinfo {volume} {113}},\ \bibinfo {pages} {104034} (\bibinfo {year} {2026})},\ \Eprint {https://arxiv.org/abs/2601.23230} {arXiv:2601.23230 [gr-qc]} \BibitemShut {NoStop}%
\bibitem [{\citenamefont {Zosso}\ \emph {et~al.}(2026)\citenamefont {Zosso}, \citenamefont {Maga\~na Zertuche}, \citenamefont {Gasparotto}, \citenamefont {Cogez}, \citenamefont {Inchausp\'e},\ and\ \citenamefont {Jacobs}}]{ZossoEtAl2026}%
  \BibitemOpen
  \bibfield  {author} {\bibinfo {author} {\bibfnamefont {J.}~\bibnamefont {Zosso}}, \bibinfo {author} {\bibfnamefont {L.}~\bibnamefont {Maga\~na Zertuche}}, \bibinfo {author} {\bibfnamefont {S.}~\bibnamefont {Gasparotto}}, \bibinfo {author} {\bibfnamefont {A.}~\bibnamefont {Cogez}}, \bibinfo {author} {\bibfnamefont {H.}~\bibnamefont {Inchausp\'e}},\ and\ \bibinfo {author} {\bibfnamefont {M.}~\bibnamefont {Jacobs}},\ }\href {https://doi.org/10.1103/51xv-zlfy} {\bibfield  {journal} {\bibinfo  {journal} {Phys. Rev. D}\ }\textbf {\bibinfo {volume} {113}},\ \bibinfo {pages} {104033} (\bibinfo {year} {2026})},\ \Eprint {https://arxiv.org/abs/2601.23019} {arXiv:2601.23019 [gr-qc]} \BibitemShut {NoStop}%
\bibitem [{\citenamefont {Heisenberg}\ \emph {et~al.}(2023)\citenamefont {Heisenberg}, \citenamefont {Yunes},\ and\ \citenamefont {Zosso}}]{HeisenbergYunesZosso2023}%
  \BibitemOpen
  \bibfield  {author} {\bibinfo {author} {\bibfnamefont {L.}~\bibnamefont {Heisenberg}}, \bibinfo {author} {\bibfnamefont {N.}~\bibnamefont {Yunes}},\ and\ \bibinfo {author} {\bibfnamefont {J.}~\bibnamefont {Zosso}},\ }\href {https://doi.org/10.1103/PhysRevD.108.024010} {\bibfield  {journal} {\bibinfo  {journal} {Phys. Rev. D}\ }\textbf {\bibinfo {volume} {108}},\ \bibinfo {pages} {024010} (\bibinfo {year} {2023})},\ \Eprint {https://arxiv.org/abs/2303.02021} {arXiv:2303.02021 [gr-qc]} \BibitemShut {NoStop}%
\bibitem [{\citenamefont {Heisenberg}\ \emph {et~al.}(2024)\citenamefont {Heisenberg}, \citenamefont {Xu},\ and\ \citenamefont {Zosso}}]{HeisenbergXuZosso2024}%
  \BibitemOpen
  \bibfield  {author} {\bibinfo {author} {\bibfnamefont {L.}~\bibnamefont {Heisenberg}}, \bibinfo {author} {\bibfnamefont {G.}~\bibnamefont {Xu}},\ and\ \bibinfo {author} {\bibfnamefont {J.}~\bibnamefont {Zosso}},\ }\href {https://doi.org/10.1088/1475-7516/2024/05/119} {\bibfield  {journal} {\bibinfo  {journal} {JCAP}\ }\textbf {\bibinfo {volume} {05}},\ \bibinfo {pages} {119}},\ \Eprint {https://arxiv.org/abs/2401.05936} {arXiv:2401.05936 [gr-qc]} \BibitemShut {NoStop}%
\bibitem [{\citenamefont {Zosso}(2025)}]{Zosso2025Isaacson}%
  \BibitemOpen
  \bibfield  {author} {\bibinfo {author} {\bibfnamefont {J.}~\bibnamefont {Zosso}},\ }\href@noop {} {\bibinfo {title} {Continuing {Isaacson's} legacy: A general metric theory perspective on gravitational memory and the non-linearity of gravity}} (\bibinfo {year} {2025}),\ \Eprint {https://arxiv.org/abs/2505.17603} {arXiv:2505.17603 [gr-qc]} \BibitemShut {NoStop}%
\bibitem [{\citenamefont {Maibach}\ and\ \citenamefont {Zosso}(2026)}]{Maibach:2026wpz}%
  \BibitemOpen
  \bibfield  {author} {\bibinfo {author} {\bibfnamefont {D.}~\bibnamefont {Maibach}}\ and\ \bibinfo {author} {\bibfnamefont {J.}~\bibnamefont {Zosso}},\ }\href {https://doi.org/10.1103/8ndd-y8dk} {\bibfield  {journal} {\bibinfo  {journal} {Phys. Rev. D}\ }\textbf {\bibinfo {volume} {113}},\ \bibinfo {pages} {124085} (\bibinfo {year} {2026})},\ \Eprint {https://arxiv.org/abs/2601.07091} {arXiv:2601.07091 [gr-qc]} \BibitemShut {NoStop}%
\bibitem [{\citenamefont {Weinberg}(1965)}]{Weinberg1965}%
  \BibitemOpen
  \bibfield  {author} {\bibinfo {author} {\bibfnamefont {S.}~\bibnamefont {Weinberg}},\ }\href {https://doi.org/10.1103/PhysRev.140.B516} {\bibfield  {journal} {\bibinfo  {journal} {Phys. Rev.}\ }\textbf {\bibinfo {volume} {140}},\ \bibinfo {pages} {B516} (\bibinfo {year} {1965})}\BibitemShut {NoStop}%
\bibitem [{\citenamefont {Strominger}(2014)}]{Strominger2014BMS}%
  \BibitemOpen
  \bibfield  {author} {\bibinfo {author} {\bibfnamefont {A.}~\bibnamefont {Strominger}},\ }\href {https://doi.org/10.1007/JHEP07(2014)152} {\bibfield  {journal} {\bibinfo  {journal} {J. High Energy Phys.}\ }\textbf {\bibinfo {volume} {2014}}\bibfield  {number} {\bibinfo  {number} { (07)},\ \bibinfo {pages} {152}},\ }\Eprint {https://arxiv.org/abs/1312.2229} {arXiv:1312.2229 [hep-th]} \BibitemShut {NoStop}%
\bibitem [{\citenamefont {He}\ \emph {et~al.}(2015)\citenamefont {He}, \citenamefont {Lysov}, \citenamefont {Mitra},\ and\ \citenamefont {Strominger}}]{HeLysovMitraStrominger2015}%
  \BibitemOpen
  \bibfield  {author} {\bibinfo {author} {\bibfnamefont {T.}~\bibnamefont {He}}, \bibinfo {author} {\bibfnamefont {V.}~\bibnamefont {Lysov}}, \bibinfo {author} {\bibfnamefont {P.}~\bibnamefont {Mitra}},\ and\ \bibinfo {author} {\bibfnamefont {A.}~\bibnamefont {Strominger}},\ }\href {https://doi.org/10.1007/JHEP05(2015)151} {\bibfield  {journal} {\bibinfo  {journal} {J. High Energy Phys.}\ }\textbf {\bibinfo {volume} {2015}}\bibfield  {number} {\bibinfo  {number} { (05)},\ \bibinfo {pages} {151}},\ }\Eprint {https://arxiv.org/abs/1401.7026} {arXiv:1401.7026 [hep-th]} \BibitemShut {NoStop}%
\bibitem [{\citenamefont {He}\ \emph {et~al.}(2014)\citenamefont {He}, \citenamefont {Mitra}, \citenamefont {Porfyriadis},\ and\ \citenamefont {Strominger}}]{HMPS2014}%
  \BibitemOpen
  \bibfield  {author} {\bibinfo {author} {\bibfnamefont {T.}~\bibnamefont {He}}, \bibinfo {author} {\bibfnamefont {P.}~\bibnamefont {Mitra}}, \bibinfo {author} {\bibfnamefont {A.~P.}\ \bibnamefont {Porfyriadis}},\ and\ \bibinfo {author} {\bibfnamefont {A.}~\bibnamefont {Strominger}},\ }\href {https://doi.org/10.1007/JHEP10(2014)112} {\bibfield  {journal} {\bibinfo  {journal} {J. High Energy Phys.}\ }\textbf {\bibinfo {volume} {2014}}\bibfield  {number} {\bibinfo  {number} { (10)},\ \bibinfo {pages} {112}},\ }\Eprint {https://arxiv.org/abs/1407.3789} {arXiv:1407.3789 [hep-th]} \BibitemShut {NoStop}%
\bibitem [{\citenamefont {Strominger}\ and\ \citenamefont {Zhiboedov}(2016)}]{StromingerZhiboedov2016}%
  \BibitemOpen
  \bibfield  {author} {\bibinfo {author} {\bibfnamefont {A.}~\bibnamefont {Strominger}}\ and\ \bibinfo {author} {\bibfnamefont {A.}~\bibnamefont {Zhiboedov}},\ }\href {https://doi.org/10.1007/JHEP01(2016)086} {\bibfield  {journal} {\bibinfo  {journal} {J. High Energy Phys.}\ }\textbf {\bibinfo {volume} {2016}}\bibfield  {number} {\bibinfo  {number} { (01)},\ \bibinfo {pages} {086}},\ }\Eprint {https://arxiv.org/abs/1411.5745} {arXiv:1411.5745 [hep-th]} \BibitemShut {NoStop}%
\bibitem [{\citenamefont {Pasterski}(2017)}]{Pasterski2017}%
  \BibitemOpen
  \bibfield  {author} {\bibinfo {author} {\bibfnamefont {S.}~\bibnamefont {Pasterski}},\ }\href {https://doi.org/10.1007/JHEP09(2017)154} {\bibfield  {journal} {\bibinfo  {journal} {J. High Energy Phys.}\ }\textbf {\bibinfo {volume} {2017}}\bibfield  {number} {\bibinfo  {number} { (09)},\ \bibinfo {pages} {154}},\ }\Eprint {https://arxiv.org/abs/1505.00716} {arXiv:1505.00716 [hep-th]} \BibitemShut {NoStop}%
\bibitem [{\citenamefont {Strominger}(2018)}]{strominger2018lecturesinfraredstructuregravity}%
  \BibitemOpen
  \bibfield  {author} {\bibinfo {author} {\bibfnamefont {A.}~\bibnamefont {Strominger}},\ }\href@noop {} {\bibinfo {title} {Lectures on the infrared structure of gravity and gauge theory}} (\bibinfo {year} {2018}),\ \bibinfo {note} {cambridge University Press, 2018},\ \Eprint {https://arxiv.org/abs/1703.05448} {arXiv:1703.05448 [hep-th]} \BibitemShut {NoStop}%
\bibitem [{\citenamefont {Winicour}(2014)}]{Winicour2014}%
  \BibitemOpen
  \bibfield  {author} {\bibinfo {author} {\bibfnamefont {J.}~\bibnamefont {Winicour}},\ }\href {https://doi.org/10.1088/0264-9381/31/20/205003} {\bibfield  {journal} {\bibinfo  {journal} {Class. Quantum Grav.}\ }\textbf {\bibinfo {volume} {31}},\ \bibinfo {pages} {205003} (\bibinfo {year} {2014})},\ \Eprint {https://arxiv.org/abs/1407.0259} {arXiv:1407.0259 [gr-qc]} \BibitemShut {NoStop}%
\bibitem [{\citenamefont {Satishchandran}\ and\ \citenamefont {Wald}(2019)}]{SatishchandranWald2019}%
  \BibitemOpen
  \bibfield  {author} {\bibinfo {author} {\bibfnamefont {G.}~\bibnamefont {Satishchandran}}\ and\ \bibinfo {author} {\bibfnamefont {R.~M.}\ \bibnamefont {Wald}},\ }\href {https://doi.org/10.1103/PhysRevD.99.084007} {\bibfield  {journal} {\bibinfo  {journal} {Phys. Rev. D}\ }\textbf {\bibinfo {volume} {99}},\ \bibinfo {pages} {084007} (\bibinfo {year} {2019})},\ \Eprint {https://arxiv.org/abs/1901.05942} {arXiv:1901.05942 [gr-qc]} \BibitemShut {NoStop}%
\bibitem [{\citenamefont {Bondi}\ \emph {et~al.}(1962)\citenamefont {Bondi}, \citenamefont {van~der Burg},\ and\ \citenamefont {Metzner}}]{BondiVanDerBurgMetzner1962}%
  \BibitemOpen
  \bibfield  {author} {\bibinfo {author} {\bibfnamefont {H.}~\bibnamefont {Bondi}}, \bibinfo {author} {\bibfnamefont {M.~G.~J.}\ \bibnamefont {van~der Burg}},\ and\ \bibinfo {author} {\bibfnamefont {A.~W.~K.}\ \bibnamefont {Metzner}},\ }\href {https://doi.org/10.1098/rspa.1962.0161} {\bibfield  {journal} {\bibinfo  {journal} {Proc. R. Soc. Lond. A}\ }\textbf {\bibinfo {volume} {269}},\ \bibinfo {pages} {21} (\bibinfo {year} {1962})}\BibitemShut {NoStop}%
\bibitem [{\citenamefont {Sachs}(1962)}]{Sachs1962}%
  \BibitemOpen
  \bibfield  {author} {\bibinfo {author} {\bibfnamefont {R.~K.}\ \bibnamefont {Sachs}},\ }\href {https://doi.org/10.1098/rspa.1962.0206} {\bibfield  {journal} {\bibinfo  {journal} {Proc. R. Soc. Lond. A}\ }\textbf {\bibinfo {volume} {270}},\ \bibinfo {pages} {103} (\bibinfo {year} {1962})}\BibitemShut {NoStop}%
\bibitem [{\citenamefont {M{\"a}dler}\ and\ \citenamefont {Winicour}(2016)}]{MadlerWinicour2016}%
  \BibitemOpen
  \bibfield  {author} {\bibinfo {author} {\bibfnamefont {T.}~\bibnamefont {M{\"a}dler}}\ and\ \bibinfo {author} {\bibfnamefont {J.}~\bibnamefont {Winicour}},\ }\href {https://doi.org/10.4249/scholarpedia.33528} {\bibfield  {journal} {\bibinfo  {journal} {Scholarpedia}\ }\textbf {\bibinfo {volume} {11}},\ \bibinfo {pages} {33528} (\bibinfo {year} {2016})},\ \Eprint {https://arxiv.org/abs/1609.01731} {arXiv:1609.01731 [gr-qc]} \BibitemShut {NoStop}%
\bibitem [{\citenamefont {Nagarajan}\ and\ \citenamefont {Goldberg}(1985)}]{NagarajanGoldberg1985}%
  \BibitemOpen
  \bibfield  {author} {\bibinfo {author} {\bibfnamefont {R.}~\bibnamefont {Nagarajan}}\ and\ \bibinfo {author} {\bibfnamefont {J.~N.}\ \bibnamefont {Goldberg}},\ }\href {https://doi.org/10.1103/PhysRevD.31.1354} {\bibfield  {journal} {\bibinfo  {journal} {Phys. Rev. D}\ }\textbf {\bibinfo {volume} {31}},\ \bibinfo {pages} {1354} (\bibinfo {year} {1985})}\BibitemShut {NoStop}%
\bibitem [{\citenamefont {Torre}(1986)}]{Torre1986}%
  \BibitemOpen
  \bibfield  {author} {\bibinfo {author} {\bibfnamefont {C.~G.}\ \bibnamefont {Torre}},\ }\href {https://doi.org/10.1088/0264-9381/3/5/008} {\bibfield  {journal} {\bibinfo  {journal} {Class. Quantum Grav.}\ }\textbf {\bibinfo {volume} {3}},\ \bibinfo {pages} {773} (\bibinfo {year} {1986})}\BibitemShut {NoStop}%
\bibitem [{\citenamefont {Gonz{\'a}lez}\ \emph {et~al.}(2023)\citenamefont {Gonz{\'a}lez}, \citenamefont {Labrin},\ and\ \citenamefont {Miskovic}}]{GonzalezLabrinMiskovic2023}%
  \BibitemOpen
  \bibfield  {author} {\bibinfo {author} {\bibfnamefont {H.~A.}\ \bibnamefont {Gonz{\'a}lez}}, \bibinfo {author} {\bibfnamefont {O.}~\bibnamefont {Labrin}},\ and\ \bibinfo {author} {\bibfnamefont {O.}~\bibnamefont {Miskovic}},\ }\href {https://doi.org/10.1007/JHEP06(2023)165} {\bibfield  {journal} {\bibinfo  {journal} {J. High Energy Phys.}\ }\textbf {\bibinfo {volume} {2023}}\bibfield  {number} {\bibinfo  {number} { (06)},\ \bibinfo {pages} {165}},\ }\Eprint {https://arxiv.org/abs/2304.03211} {arXiv:2304.03211 [hep-th]} \BibitemShut {NoStop}%
\bibitem [{\citenamefont {Gonz{\'a}lez}\ \emph {et~al.}(2025)\citenamefont {Gonz{\'a}lez}, \citenamefont {Labrin},\ and\ \citenamefont {Miskovic}}]{GonzalezLabrinMiskovic2025}%
  \BibitemOpen
  \bibfield  {author} {\bibinfo {author} {\bibfnamefont {H.~A.}\ \bibnamefont {Gonz{\'a}lez}}, \bibinfo {author} {\bibfnamefont {O.}~\bibnamefont {Labrin}},\ and\ \bibinfo {author} {\bibfnamefont {O.}~\bibnamefont {Miskovic}},\ }\href {https://doi.org/10.1103/PhysRevD.111.025011} {\bibfield  {journal} {\bibinfo  {journal} {Phys. Rev. D}\ }\textbf {\bibinfo {volume} {111}},\ \bibinfo {pages} {025011} (\bibinfo {year} {2025})},\ \Eprint {https://arxiv.org/abs/2407.13866} {arXiv:2407.13866 [hep-th]} \BibitemShut {NoStop}%
\bibitem [{\citenamefont {{\DJ}or{\dj}evi{\'c}}\ \emph {et~al.}(2026)\citenamefont {{\DJ}or{\dj}evi{\'c}}, \citenamefont {Miskovic}, \citenamefont {Montecinos},\ and\ \citenamefont {Vuka{\v{s}}inac}}]{DordevicMiskovic2026}%
  \BibitemOpen
  \bibfield  {author} {\bibinfo {author} {\bibfnamefont {D.}~\bibnamefont {{\DJ}or{\dj}evi{\'c}}}, \bibinfo {author} {\bibfnamefont {O.}~\bibnamefont {Miskovic}}, \bibinfo {author} {\bibfnamefont {A.}~\bibnamefont {Montecinos}},\ and\ \bibinfo {author} {\bibfnamefont {T.}~\bibnamefont {Vuka{\v{s}}inac}},\ }\href {https://doi.org/10.22323/1.532.0005} {\bibfield  {journal} {\bibinfo  {journal} {PoS}\ }\textbf {\bibinfo {volume} {FGRGFT2026}},\ \bibinfo {pages} {005} (\bibinfo {year} {2026})},\ \Eprint {https://arxiv.org/abs/2607.28543} {arXiv:2607.28543 [hep-th]} \BibitemShut {NoStop}%
\bibitem [{\citenamefont {Maskawa}\ and\ \citenamefont {Yamawaki}(1976)}]{MaskawaYamawaki1976}%
  \BibitemOpen
  \bibfield  {author} {\bibinfo {author} {\bibfnamefont {T.}~\bibnamefont {Maskawa}}\ and\ \bibinfo {author} {\bibfnamefont {K.}~\bibnamefont {Yamawaki}},\ }\href {https://doi.org/10.1143/PTP.56.270} {\bibfield  {journal} {\bibinfo  {journal} {Prog. Theor. Phys.}\ }\textbf {\bibinfo {volume} {56}},\ \bibinfo {pages} {270} (\bibinfo {year} {1976})}\BibitemShut {NoStop}%
\bibitem [{\citenamefont {Barnich}\ \emph {et~al.}(2024)\citenamefont {Barnich}, \citenamefont {Majumdar}, \citenamefont {Speziale},\ and\ \citenamefont {Tan}}]{BarnichMajumdarSpezialeTan2024}%
  \BibitemOpen
  \bibfield  {author} {\bibinfo {author} {\bibfnamefont {G.}~\bibnamefont {Barnich}}, \bibinfo {author} {\bibfnamefont {S.}~\bibnamefont {Majumdar}}, \bibinfo {author} {\bibfnamefont {S.}~\bibnamefont {Speziale}},\ and\ \bibinfo {author} {\bibfnamefont {W.-D.}\ \bibnamefont {Tan}},\ }\href {https://doi.org/10.1007/JHEP05(2024)326} {\bibfield  {journal} {\bibinfo  {journal} {J. High Energy Phys.}\ }\textbf {\bibinfo {volume} {2024}}\bibfield  {number} {\bibinfo  {number} { (05)},\ \bibinfo {pages} {326}},\ }\Eprint {https://arxiv.org/abs/2401.14873} {arXiv:2401.14873 [hep-th]} \BibitemShut {NoStop}%
\bibitem [{\citenamefont {Ashtekar}\ and\ \citenamefont {Streubel}(1981)}]{AshtekarStreubel1981}%
  \BibitemOpen
  \bibfield  {author} {\bibinfo {author} {\bibfnamefont {A.}~\bibnamefont {Ashtekar}}\ and\ \bibinfo {author} {\bibfnamefont {M.}~\bibnamefont {Streubel}},\ }\href {https://doi.org/10.1098/rspa.1981.0109} {\bibfield  {journal} {\bibinfo  {journal} {Proc. R. Soc. Lond. A}\ }\textbf {\bibinfo {volume} {376}},\ \bibinfo {pages} {585} (\bibinfo {year} {1981})}\BibitemShut {NoStop}%
\bibitem [{\citenamefont {Ashtekar}(1987)}]{Ashtekar1987}%
  \BibitemOpen
  \bibfield  {author} {\bibinfo {author} {\bibfnamefont {A.}~\bibnamefont {Ashtekar}},\ }\href@noop {} {\emph {\bibinfo {title} {Asymptotic Quantization: Based on 1984 Naples Lectures}}}\ (\bibinfo  {publisher} {Bibliopolis},\ \bibinfo {address} {Naples},\ \bibinfo {year} {1987})\BibitemShut {NoStop}%
\bibitem [{\citenamefont {Wald}\ and\ \citenamefont {Zoupas}(2000)}]{WaldZoupas2000}%
  \BibitemOpen
  \bibfield  {author} {\bibinfo {author} {\bibfnamefont {R.~M.}\ \bibnamefont {Wald}}\ and\ \bibinfo {author} {\bibfnamefont {A.}~\bibnamefont {Zoupas}},\ }\href {https://doi.org/10.1103/PhysRevD.61.084027} {\bibfield  {journal} {\bibinfo  {journal} {Phys. Rev. D}\ }\textbf {\bibinfo {volume} {61}},\ \bibinfo {pages} {084027} (\bibinfo {year} {2000})},\ \Eprint {https://arxiv.org/abs/gr-qc/9911095} {arXiv:gr-qc/9911095} \BibitemShut {NoStop}%
\bibitem [{\citenamefont {Riello}\ and\ \citenamefont {Schiavina}(2024)}]{RielloSchiavina2024}%
  \BibitemOpen
  \bibfield  {author} {\bibinfo {author} {\bibfnamefont {A.}~\bibnamefont {Riello}}\ and\ \bibinfo {author} {\bibfnamefont {M.}~\bibnamefont {Schiavina}},\ }\bibfield  {journal} {\bibinfo  {journal} {Ann. Henri Poincar{\'e}}\ }\href {https://doi.org/10.1007/s00023-024-01428-z} {10.1007/s00023-024-01428-z} (\bibinfo {year} {2024}),\ \Eprint {https://arxiv.org/abs/2303.03531} {arXiv:2303.03531 [math-ph]} \BibitemShut {NoStop}%
\bibitem [{\citenamefont {Andrade~e Silva}\ and\ \citenamefont {Speziale}(2026)}]{AndradeSilvaSpeziale2026}%
  \BibitemOpen
  \bibfield  {author} {\bibinfo {author} {\bibfnamefont {R.}~\bibnamefont {Andrade~e Silva}}\ and\ \bibinfo {author} {\bibfnamefont {S.}~\bibnamefont {Speziale}},\ }\href@noop {} {\bibfield  {journal} {\bibinfo  {journal} {arXiv e-prints}\ } (\bibinfo {year} {2026})},\ \Eprint {https://arxiv.org/abs/2605.13804} {arXiv:2605.13804 [hep-th]} \BibitemShut {NoStop}%
\bibitem [{\citenamefont {Campiglia}\ \emph {et~al.}(2019)\citenamefont {Campiglia}, \citenamefont {Freidel}, \citenamefont {Hopfm{\"u}ller},\ and\ \citenamefont {Soni}}]{CampigliaFreidelHopfmullerSoni2019}%
  \BibitemOpen
  \bibfield  {author} {\bibinfo {author} {\bibfnamefont {M.}~\bibnamefont {Campiglia}}, \bibinfo {author} {\bibfnamefont {L.}~\bibnamefont {Freidel}}, \bibinfo {author} {\bibfnamefont {F.}~\bibnamefont {Hopfm{\"u}ller}},\ and\ \bibinfo {author} {\bibfnamefont {R.~M.}\ \bibnamefont {Soni}},\ }\href {https://doi.org/10.1007/JHEP04(2019)003} {\bibfield  {journal} {\bibinfo  {journal} {J. High Energy Phys.}\ }\textbf {\bibinfo {volume} {2019}}\bibfield  {number} {\bibinfo  {number} { (04)},\ \bibinfo {pages} {003}},\ }\Eprint {https://arxiv.org/abs/1810.04213} {arXiv:1810.04213 [hep-th]} \BibitemShut {NoStop}%
\bibitem [{\citenamefont {Dirac}(1950)}]{Dirac1950}%
  \BibitemOpen
  \bibfield  {author} {\bibinfo {author} {\bibfnamefont {P.~A.~M.}\ \bibnamefont {Dirac}},\ }\href@noop {} {\bibfield  {journal} {\bibinfo  {journal} {Can. J. Math.}\ }\textbf {\bibinfo {volume} {2}},\ \bibinfo {pages} {129} (\bibinfo {year} {1950})}\BibitemShut {NoStop}%
\bibitem [{\citenamefont {Dirac}(1964)}]{Dirac-lectures}%
  \BibitemOpen
  \bibfield  {author} {\bibinfo {author} {\bibfnamefont {P.~A.~M.}\ \bibnamefont {Dirac}},\ }\href@noop {} {\emph {\bibinfo {title} {Lectures on Quantum Mechanics}}},\ Belfer Graduate School of Science Monographs Series\ (\bibinfo  {publisher} {Belfer Graduate School of Science, Yeshiva University},\ \bibinfo {address} {New York},\ \bibinfo {year} {1964})\ \bibinfo {note} {reprinted by Dover, 2001}\BibitemShut {NoStop}%
\bibitem [{\citenamefont {Henneaux}\ and\ \citenamefont {Teitelboim}(1992)}]{Henneaux-Teitelboim}%
  \BibitemOpen
  \bibfield  {author} {\bibinfo {author} {\bibfnamefont {M.}~\bibnamefont {Henneaux}}\ and\ \bibinfo {author} {\bibfnamefont {C.}~\bibnamefont {Teitelboim}},\ }\href@noop {} {\emph {\bibinfo {title} {Quantization of Gauge Systems}}}\ (\bibinfo  {publisher} {Princeton University Press},\ \bibinfo {address} {Princeton, NJ},\ \bibinfo {year} {1992})\BibitemShut {NoStop}%
\bibitem [{\citenamefont {Dirac}(1949)}]{Dirac1949}%
  \BibitemOpen
  \bibfield  {author} {\bibinfo {author} {\bibfnamefont {P.~A.~M.}\ \bibnamefont {Dirac}},\ }\href {https://doi.org/10.1103/RevModPhys.21.392} {\bibfield  {journal} {\bibinfo  {journal} {Rev. Mod. Phys.}\ }\textbf {\bibinfo {volume} {21}},\ \bibinfo {pages} {392} (\bibinfo {year} {1949})}\BibitemShut {NoStop}%
\bibitem [{\citenamefont {Choquet-Bruhat}\ \emph {et~al.}(2011)\citenamefont {Choquet-Bruhat}, \citenamefont {Chru{\'s}ciel},\ and\ \citenamefont {Mart{\'\i}n-Garc{\'\i}a}}]{ChoquetBruhatChruscielMartinGarcia2011}%
  \BibitemOpen
  \bibfield  {author} {\bibinfo {author} {\bibfnamefont {Y.}~\bibnamefont {Choquet-Bruhat}}, \bibinfo {author} {\bibfnamefont {P.~T.}\ \bibnamefont {Chru{\'s}ciel}},\ and\ \bibinfo {author} {\bibfnamefont {J.~M.}\ \bibnamefont {Mart{\'\i}n-Garc{\'\i}a}},\ }\href {https://doi.org/10.1007/s00023-011-0076-5} {\bibfield  {journal} {\bibinfo  {journal} {Annales Henri Poincar{\'e}}\ }\textbf {\bibinfo {volume} {12}},\ \bibinfo {pages} {419} (\bibinfo {year} {2011})},\ \Eprint {https://arxiv.org/abs/1006.4467} {arXiv:1006.4467 [gr-qc]} \BibitemShut {NoStop}%
\bibitem [{\citenamefont {Fierz}\ and\ \citenamefont {Pauli}(1939)}]{FierzPauli1939}%
  \BibitemOpen
  \bibfield  {author} {\bibinfo {author} {\bibfnamefont {M.}~\bibnamefont {Fierz}}\ and\ \bibinfo {author} {\bibfnamefont {W.}~\bibnamefont {Pauli}},\ }\href {https://doi.org/10.1098/rspa.1939.0140} {\bibfield  {journal} {\bibinfo  {journal} {Proc. R. Soc. Lond. A}\ }\textbf {\bibinfo {volume} {173}},\ \bibinfo {pages} {211} (\bibinfo {year} {1939})}\BibitemShut {NoStop}%
\bibitem [{\citenamefont {Reisenberger}(2008)}]{Reisenberger2008}%
  \BibitemOpen
  \bibfield  {author} {\bibinfo {author} {\bibfnamefont {M.~P.}\ \bibnamefont {Reisenberger}},\ }\href {https://doi.org/10.1103/PhysRevLett.101.211101} {\bibfield  {journal} {\bibinfo  {journal} {Phys. Rev. Lett.}\ }\textbf {\bibinfo {volume} {101}},\ \bibinfo {pages} {211101} (\bibinfo {year} {2008})},\ \Eprint {https://arxiv.org/abs/0712.2541} {arXiv:0712.2541 [gr-qc]} \BibitemShut {NoStop}%
\bibitem [{\citenamefont {Campiglia}\ \emph {et~al.}(2018)\citenamefont {Campiglia}, \citenamefont {Coito},\ and\ \citenamefont {Mizera}}]{CampigliaCoitoMizera2018}%
  \BibitemOpen
  \bibfield  {author} {\bibinfo {author} {\bibfnamefont {M.}~\bibnamefont {Campiglia}}, \bibinfo {author} {\bibfnamefont {L.}~\bibnamefont {Coito}},\ and\ \bibinfo {author} {\bibfnamefont {S.}~\bibnamefont {Mizera}},\ }\href {https://doi.org/10.1103/PhysRevD.97.046002} {\bibfield  {journal} {\bibinfo  {journal} {Phys. Rev. D}\ }\textbf {\bibinfo {volume} {97}},\ \bibinfo {pages} {046002} (\bibinfo {year} {2018})},\ \Eprint {https://arxiv.org/abs/1703.07885} {arXiv:1703.07885 [hep-th]} \BibitemShut {NoStop}%
\bibitem [{\citenamefont {Ashtekar}(2015)}]{Ashtekar2014}%
  \BibitemOpen
  \bibfield  {author} {\bibinfo {author} {\bibfnamefont {A.}~\bibnamefont {Ashtekar}},\ }\href@noop {} {\bibfield  {journal} {\bibinfo  {journal} {Surveys Diff. Geom.}\ }\textbf {\bibinfo {volume} {20}},\ \bibinfo {pages} {99} (\bibinfo {year} {2015})},\ \Eprint {https://arxiv.org/abs/1409.1800} {arXiv:1409.1800 [gr-qc]} \BibitemShut {NoStop}%
\bibitem [{\citenamefont {Ashtekar}\ \emph {et~al.}(2018)\citenamefont {Ashtekar}, \citenamefont {Campiglia},\ and\ \citenamefont {Laddha}}]{AshtekarCampigliaLaddha2018}%
  \BibitemOpen
  \bibfield  {author} {\bibinfo {author} {\bibfnamefont {A.}~\bibnamefont {Ashtekar}}, \bibinfo {author} {\bibfnamefont {M.}~\bibnamefont {Campiglia}},\ and\ \bibinfo {author} {\bibfnamefont {A.}~\bibnamefont {Laddha}},\ }\href {https://doi.org/10.1007/s10714-018-2464-3} {\bibfield  {journal} {\bibinfo  {journal} {Gen. Relativ. Gravit.}\ }\textbf {\bibinfo {volume} {50}},\ \bibinfo {pages} {140} (\bibinfo {year} {2018})},\ \Eprint {https://arxiv.org/abs/1808.07093} {arXiv:1808.07093 [gr-qc]} \BibitemShut {NoStop}%
\bibitem [{\citenamefont {Kalb}\ and\ \citenamefont {Ramond}(1974)}]{Kalb-Ramond}%
  \BibitemOpen
  \bibfield  {author} {\bibinfo {author} {\bibfnamefont {M.}~\bibnamefont {Kalb}}\ and\ \bibinfo {author} {\bibfnamefont {P.}~\bibnamefont {Ramond}},\ }\href {https://doi.org/10.1103/PhysRevD.9.2273} {\bibfield  {journal} {\bibinfo  {journal} {Phys. Rev. D}\ }\textbf {\bibinfo {volume} {9}},\ \bibinfo {pages} {2273} (\bibinfo {year} {1974})}\BibitemShut {NoStop}%
\bibitem [{\citenamefont {Francia}\ and\ \citenamefont {Heissenberg}(2018)}]{FranciaHeissenberg2018}%
  \BibitemOpen
  \bibfield  {author} {\bibinfo {author} {\bibfnamefont {D.}~\bibnamefont {Francia}}\ and\ \bibinfo {author} {\bibfnamefont {C.}~\bibnamefont {Heissenberg}},\ }\href {https://doi.org/10.1103/PhysRevD.98.105003} {\bibfield  {journal} {\bibinfo  {journal} {Phys. Rev. D}\ }\textbf {\bibinfo {volume} {98}},\ \bibinfo {pages} {105003} (\bibinfo {year} {2018})},\ \Eprint {https://arxiv.org/abs/1810.05634} {arXiv:1810.05634 [hep-th]} \BibitemShut {NoStop}%
\end{thebibliography}%
\end{document}